\documentclass[twocolumn]{aastex631}
\usepackage{float}
\usepackage{needspace}

\begin{document}

\title{A Steep Positive Metallicity Gradient and Central Metal-bearing Outflows in the z=6.2 Starburst Galaxy J0217-0208}

\author[0009-0005-2116-2564]{Mansi Gupta}
\affiliation{Department of Physics and Astronomy, University of Kentucky, 505 Rose Street, Lexington, KY 40506, USA}

\author[0000-0003-4792-9119]{Ryan L. Sanders}
\affiliation{Department of Physics and Astronomy, University of Kentucky, 505 Rose Street, Lexington, KY 40506, USA}

\author[0000-0002-6047-430X]
{Yuichi Harikane}
\affiliation{Department of Astronomy, Graduate School of Science, Kyoto University, Kitashirakawa-Oiwake-cho, Sakyo-ku, Kyoto 606-8502, Japan}

\author[0000-0001-5860-3419]{Tucker Jones}
\affiliation{Department of Physics and Astronomy, University of California, Davis, 1 Shields Avenue, Davis, CA 95616, USA}

\author[0000-0001-7782-7071]{Richard Ellis}
\affiliation{Department of Physics \& Astronomy, University College London, Gower St., London WC1E 9BT, United Kingdom}

\author[0000-0002-1049-6658]{Masami Ouchi}
\affiliation{National Astronomical Observatory of Japan, 2-21-1 Osawa, Mitaka, Tokyo 181-8588, Japan}
\affiliation{Institute for Cosmic Ray Research, The University of Tokyo, 5-1-5 Kashiwanoha, Kashiwa, Chiba 277-8582, Japan}
\affiliation{Department of Astronomical Science, SOKENDAI (The Graduate University for Advanced Studies), Osawa 2-21-1, Mitaka, Tokyo 181-8588, Japan}
\affiliation{Kavli Institute for the Physics and Mathematics of the Universe (WPI), University of Tokyo, Kashiwa, Chiba 277-8583, Japan}

\author[0000-0001-7459-6335]{Nicolas Laporte}
\affiliation{Aix-Marseille Universit\'e, CNRS, CNES, LAM (Laboratoire d'Astrophysique de Marseille), UMR 7326, 13388 Marseille, France}

\author[0000-0002-4140-1367]{Guido Roberts-Borsani}
\affiliation{Department of Physics \& Astronomy, University College London, Gower St., London WC1E 6BT, UK}

\author[0000-0003-1561-3814]{Harley Katz}
\affiliation{Department of Astronomy \& Astrophysics, University of Chicago, 5640 S Ellis Avenue, Chicago, IL 60637, USA}
\affiliation{Kavli Institute for Cosmological Physics, University of Chicago, Chicago, IL 60637, USA}

\author[0000-0003-2965-5070]{Kimihiko Nakajima}
\affiliation{Institute of Liberal Arts and Science, Kanazawa University, Kakuma-machi, Kanazawa, Ishikawa, 920-1192, Japan}

\author[0000-0001-9011-7605]{Yoshiaki Ono}
\affiliation{Institute for Cosmic Ray Research, The University of Tokyo, 5-1-5 Kashiwanoha, Kashiwa, Chiba 277-8582, Japan}

\begin{abstract}
We present a spatially resolved study of gas-phase metallicity, ionization, and kinematics of J0217-0208, a highly UV-luminous ($M_{\rm UV}=-23.3$), compact starburst galaxy at 
$z=6.204$, using JWST/NIRSpec integral-field spectroscopy. Applying strong-line metallicity calibrations yields a steep positive metallicity gradient of $d\mathrm{log(O/H)}/dr=+0.226\pm0.023$~dex~kpc$^{-1}$, confirmed in stacked annular-binned spectra and individual spaxels extending out to 2.84~kpc. This positive gradient is among the 
steepest reported at high redshift. A steep positive gradient is also recovered from four independent azimuthal quadrants. Direct electron-temperature 
metallicities agree with the strong-line estimates within the central 1.42~kpc, but auroral lines are not detected at larger radii and so cannot be used to independently constrain the 
full gradient. Rest-optical excitation diagnostics favor star formation as the dominant ionizing source, with no compelling evidence for an AGN. Broad [O\,{\sc iii}]$\lambda5008$ and H$\alpha$ emission with intrinsic FWHM values of 
$\approx500$~km~s$^{-1}$, together with Mg\,\textsc{ii} absorption blueshifted by $389\pm60$~km~s$^{-1}$, establish 
the presence of a central, metal-bearing outflow. This outflow and the positive metallicity gradient coexist 
with gas kinematics indicating strong ordered rotation. These features favor a scenario in which the positive metallicity gradient is driven by preferential removal of enriched material from central regions by stellar feedback, potentially followed by reaccretion at larger radii. 
J0217-0208 may thus represent a short-lived phase of efficient metal redistribution following an intense central starburst, providing a view into intense baryon cycling during the epoch of reionization.

\end{abstract}


\section{Introduction}

The spatial distribution of metals in galaxies reflects the interplay between chemical enrichment, gas accretion, and stellar feedback. Centrally concentrated star formation and inside-out galaxy growth can establish negative gas-phase metallicity gradients, while gas flows can substantially modify these gradients. Positive metallicity gradients are particularly interesting because they deviate from the expected pattern of central enrichment. Preferential accretion of metal-poor gas into the galaxy center can dilute metals in the central interstellar medium (ISM), producing a positive metallicity gradient \citep{Cresci2010}. Alternatively, simulations show that bursty star formation can inject feedback and drive outflows that flatten pre-existing negative gradients or produce positive gradients through the preferential removal of enriched material from the central regions \citep{Ma2017,Sun2025}. The subsequent recycling of enriched gas through the circumgalactic medium can further redistribute metals within galaxies \citep{Muratov2017,Grand2019}. Metallicity gradients therefore provide important constraints on the baryon cycle.

The James Webb Space Telescope (JWST) has enabled spatially resolved studies of gas-phase metallicity during the first billion years of cosmic history through observations of rest-frame optical nebular emission. Recent JWST/NIRSpec integral-field unit (IFU) observations have revealed a wide range of metallicity gradients in high-redshift galaxies. Positive gradients and localized metallicity variations on kpc scales have been identified in interacting systems \citep{Arribas2024SPT0311}, while several galaxies at $z\sim6$--$8$ exhibit gradients consistent with being flat \citep{Venturi2024,Scholtz2025COS3018,Ivey2026}. Studies of massive star-forming galaxies at $z=4$--$6$ generally find flat or mildly positive metallicity gradients \citep{Fujimoto2025,Lee2026}, whereas both positive and negative gradients have been measured at $z=7.2$--$9.5$ \citep{Koller2026}. Cosmological simulations predict systematically flatter metallicity gradients in galaxies with bursty stellar feedback than in those with smoother feedback prescriptions \citep{Garcia2026}. However, steep positive gradients remain uncommon, particularly in massive galaxies \citep{Garcia2026,Sun2026}. Understanding the origin of these gradients is therefore important for constraining stellar feedback and metal redistribution in early galaxies. 

Observations of galactic outflows provide a means of investigating the connection between stellar feedback and metallicity gradients. Broad rest-frame optical emission lines have been used to identify ionized outflows in galaxies during the epoch of reionization \citep{Carniani2024}, with recent studies linking outflow activity to bursts of star formation \citep{SaldanaLopez2025}. In particular, \citet{RodriguezDelPino2026} find that outflowing ionized gas in massive high-redshift star-forming galaxies is, on average, more metal-rich than the ambient ISM, providing observational evidence for the preferential removal of metals through outflows. Blueshifted absorption in low-ionization transitions, such as Mg\,\textsc{ii}, provides a complementary probe of outflowing gas along the line of sight to the stellar continuum \citep{Prochaska2011,Kehoe2025,Kehoe2026}. Recent JWST observations have extended these absorption-line measurements into the epoch of reionization \citep{Lyu2026,VasanGC2026,Zhu2026}. Combining spatially resolved metallicity measurements with emission- and absorption-line kinematics can therefore help establish the role of outflows in shaping the metallicity distribution of individual galaxies.

Interpreting spatial variations in metallicity requires accounting for the physical conditions of the ionized gas. High-redshift star-forming galaxies exhibit systematically different rest-frame optical emission-line ratios from those of local galaxies, reflecting differences in their ionizing spectra and nebular conditions \citep{Cameron2023JADES,Shapley2025AURORA}. Empirical strong-line calibrations based on direct electron-temperature metallicities of high-redshift galaxies provide a more appropriate framework for abundance measurements in these systems \citep{Cataldi2025,Sanders2026}. The temperature-sensitive [O\,\textsc{iii}]\,$\lambda4364$ auroral line enables direct electron-temperature ($T_{\rm e}$) metallicity measurements, although its weakness often limits the spatial coverage of such measurements \citep{Ivey2026,Stanghellini2026}. Contributions from active galactic nuclei (AGN) can also affect metallicities inferred using strong-line calibrations derived for star-forming galaxies \citep{Ivey2026}. Classical and auroral-line excitation diagnostics provide complementary constraints on the dominant ionization source \citep{Mazzolari2024Diagnostics}, although distinguishing AGN from star formation using rest-frame optical line ratios remains challenging at high redshift \citep{Scholtz2025JADES,Juodzbalis2026JADES}.

J0217-0208 at $z_{\rm sys}=6.204$ provides a particularly compelling case for investigating the effects of stellar feedback on chemical enrichment in an extreme starburst in early galaxy assembly. It is a very UV-luminous ($M_{\rm UV}=-23.3$) starburst galaxy with a relatively high stellar mass of $\log(M_*/M_\odot)=10.2^{+0.1}_{-0.2}$ \citep{Harikane2020,Harikane2025}. Its compact rest-UV morphology ($r_{\rm eff}\simeq266$~pc), young stellar population, extreme star formation rate surface density ($\Sigma_{\rm SFR}\simeq316~M_\odot~{\rm yr}^{-1}~{\rm kpc}^{-2}$), and super-solar nitrogen-to-oxygen abundance ratio distinguish it from typical star-forming galaxies at comparable redshifts \citep{MarquesChaves2026}. Previous ALMA observations of [C\,\textsc{ii}]~$158\,\mu$m revealed gas kinematics consistent with ordered rotation \citep{Harikane2020}, while galaxy-integrated JWST/NIRSpec spectroscopy revealed complex density and temperature structure in the ionized gas and broad nebular emission indicative of outflows \citep{Harikane2025,MarquesChaves2026}. The coexistence of intense star formation, outflow activity, and ordered gas motions makes J0217-0208 an unusual system to investigate how stellar feedback redistributes metals in a massive galaxy during the epoch of reionization. However, the spatial distribution of its gas-phase metallicity and its relation to the gas kinematics remain unexplored.

In this work, we use JWST/NIRSpec IFU observations to investigate the spatially resolved gas-phase metallicity, ionization conditions, and kinematics of J0217-0208. We derive metallicities from individual spaxels and spectra stacked within radial annuli using empirical high-redshift strong-line calibrations, examine azimuthal variations in the metallicity gradient, and compare the central metallicities with those derived using the direct-$T_{\rm e}$ method. We investigate the dominant ionization source using classical and auroral-line excitation diagnostics and examine outflow activity through broad H$\alpha$ and [O\,{\sc iii}]$\lambda5008$ emission and the Mg\,\textsc{ii} absorption--emission profile. By combining these measurements with the large-scale ionized-gas velocity field, we investigate the physical origin of the metallicity distribution in J0217-0208 and assess the role of stellar feedback in redistributing metals within this extreme starburst.

The paper is organized as follows. Section~\ref{sec:Observations_and_Data_Preparation} describes the observations and data processing, and Section~\ref{sec:analysis} presents the analysis methods. We report the results in Section~\ref{sec:results}, discuss their physical interpretation and limitations in Section~\ref{sec:discussion}, and summarize our conclusions in Section~\ref{sec:summary}. Throughout this work, gas-phase metallicity refers to the oxygen abundance expressed as $12+\log(\mathrm{O/H})$. We adopt a flat $\Lambda$CDM cosmology with $H_0=67.66$~km~s$^{-1}$~Mpc$^{-1}$, $\Omega_{\rm m}=0.3097$, and $\Omega_\Lambda=0.6888$ \citep{Planck2020}.

\section{Observations and Data Processing}
\label{sec:Observations_and_Data_Preparation}

\subsection{J0217 and JWST observations}
\label{sec:target_observations}
We study J0217-0208 (hereafter J0217), a galaxy at $z_{\rm sys}=6.204$ observed with the JWST/NIRSpec integral-field-unit as part of Cycle 1 programme GO-1657 (PIs: Y.~Harikane and R.~L.~Sanders). The programme targeted galaxies with existing ALMA detections of [O\,\textsc{iii}]\,$88\,\mu$m to combine optical and far-infrared constraints on electron density, temperature, and gas-phase metallicity \citep{Harikane2025}.

The J0217 observations used the G235H/F170LP and  G395H/F290LP configurations, with exposure
times of 4.6 and 1.2~h, respectively, and a nominal spectral resolving
power of $R\sim2700$. Together, these settings cover the rest-frame near-ultraviolet and optical lines used here, from Mg\,\textsc{ii} to
H$\alpha$ and [N\,\textsc{ii}], while resolving the [O\,\textsc{ii}]\,$\lambda\lambda3727,3730$ doublet. The observations and an analysis of the integrated spectra were presented in \citet{Harikane2025}. Here, we use the same NIRSpec data to examine the spatial distributions of oxygen abundance, ionization conditions, and gas kinematics within J0217.

\subsection{NIRSpec IFU data processing}
\label{sec:cube_processing}

We used the reduced NIRSpec cubes described by \citet{Harikane2025}.
The raw exposures were retrieved from the Mikulski Archive for Space
Telescopes and processed with version~1.12.5 of the JWST calibration
pipeline, using the Calibration Reference Data System context
\texttt{jwst\_1189.pmap}. After the detector-level processing,
\textsc{NSClean} \citep{Rauscher2024} was applied to suppress correlated
$1/f$ noise. The exposures were then calibrated and reconstructed into
three-dimensional cubes with a spatial sampling of
$0.05''\,\mathrm{pixel}^{-1}$.

The dithered cubes were registered using \texttt{reproject} \citep{Robitaille2023}, with residual artifacts rejected by sigma clipping before median combination. A median background spectrum was estimated, smoothed over 100 spectral channels, and subtracted from the combined cube. Astrometric offsets were corrected by comparing
the NIRSpec continuum image with the NIRCam F150W image.

\subsection{PSF homogenization, uncertainty rescaling, and spatial registration}
\label{sec:PSF}
Before spatially resolved emission-line fluxes were measured, we homogenized the spatial resolution of the JWST/NIRSpec IFU data to a common point spread function (PSF). This step is essential because the NIRSpec PSF broadens with wavelength, and uncorrected wavelength-dependent resolution differences can introduce artificial spatial structure into emission-line ratios. We adopted the empirical wavelength-dependent PSF prescription of \citet{DEugenio2024PSF} which characterized the NIRSpec/IFU PSF using independent measurement comparisons between synthetic NIRSpec and NIRCam imaging, finding a wavelength-dependent and anisotropic PSF and deriving empirical relations for its FWHM along and across the IFU slices (equations 3 and 4 in that paper). We therefore matched both the G235H/F170LP and G395H/F290LP cubes to the PSF at the reddest emission line used in our analysis,  [N\,{\sc ii}] $\lambda 6585$, observed at  $\lambda_{\rm obs}=4.744\,\mu$m for $z_{\rm sys}=6.204$, corresponding to a final FWHM of $0.1653''$ ($\simeq 0.95$ proper kpc).

For each wavelength slice, we estimated the native PSF FWHM and convolved only those slices with native resolution sharper than the target PSF. We approximated the PSF as a symmetric two-dimensional Gaussian and convolved with a Gaussian kernel to yield an updated effective FWHM equal to $0.1653''$. The required Gaussian kernel was defined by subtracting the native and target PSF FWHMs in quadrature,\begin{equation}
\mathrm{FWHM}_{\rm ker}
=
\left(
\mathrm{FWHM}_{\rm target}^{2}
-
\mathrm{FWHM}_{\lambda}^{2}
\right)^{1/2}.
\label{eq:psf_kernel}
\end{equation}

The error cubes were propagated in variance space
using the squared Gaussian convolution kernels. This accounts for the variance of individual spaxels after smoothing, but does not explicitly include
spatial covariance between neighbouring spaxels.
After PSF homogenization, chip-gap wavelength regions were removed and the cubes were cropped to a common science region  of approximately $1.55''\times1.70''$ (R.A. $\times$ Dec.) around the galaxy, used for the subsequent emission-line fitting and abundance analysis.

\section{Measurements and Derived Quantities}
\label{sec:analysis}
\subsection{Spatial geometry and radial extraction}
\label{sec:spatial_geometry}

Among the rich set of rest-frame optical nebular lines observed in our data,  [O\,{\sc iii}]$\lambda5008$ provides the highest S/N spatially resolved emission and consequently the most robust tracer of the morphology of the ionized gas. We adopted the spatial distribution of the [O \,{\sc iii}] $\lambda5008$ emission line as the framework for the resolved analysis of the galaxy J0217. This choice is also matched to the principal objective of the work, which is to measure the spatially resolved gas-phase oxygen abundance, inferred from nebular emission arising from the ionized interstellar medium. 
We therefore define the spatial geometry from the ionized-gas emission, which directly traces the component used for our gas-phase abundance measurements.
 Similar emission-line-based definitions of the spatial geometry have been adopted in recent JWST studies of resolved chemical abundances, using either [O\,{\sc iii}]$\lambda5008$ or H$\alpha$ to determine the center and projected geometries of the ionized gas \citep{Fujimoto2025, Lee2026}.

To determine the center and projected shape of the ionized gas, we fit the full [O\,{\sc iii}] $\lambda5008$ flux map with a two-dimensional S\'{e}rsic model. The model centroid, ellipticity, and orientation are allowed to vary freely. Before comparison with the observed map, the intrinsic S\'{e}rsic model is convolved with a Gaussian representation of the final PSF-homogenized spatial response with ${\rm FWHM}_{\rm PSF}=0.1653''$ at a spatial sampling of $0.05''$~spaxel$^{-1}$. PSF-convolved S\'{e}rsic modelling has similarly been used to establish the structural reference frame for spatially resolved spectroscopic analyses \citep{Ivey2026, Ju2026}.

The S\'{e}rsic fit to the [O\,{\sc iii}] $\lambda5008$ emission map yielded an axis ratio of $q=b/a=0.937\pm0.003$ and an effective radius of $R_{\rm e}=0.1673\pm0.0010''$ ($0.961\pm0.006$ kpc). For comparison, a PSF-convolved S\'{e}rsic fit to the NIRCam F410M image yielded an axis ratio of $q=0.986\pm0.014$ and a nominal effective radius of $R_{\rm e}=0.219\pm0.030''$ ($1.261\pm0.175$ kpc). Both measurements indicate nearly circular projected morphologies, supporting our use of circular rather than elliptical galactocentric radii.
Therefore, we adopt the S\'{e}rsic centroid as the origin of the spatial analysis for the entire work, and use the circular rather than elliptical galactocentric radii. For a pixel at coordinates $(x_i,y_i)$, we define its projected galactocentric radius in arcseconds as %
\begin{equation}
r_i =
p\,
\sqrt{(x_i-x_{\rm c})^2+(y_i-y_{\rm c})^2},
\end{equation}
where $(x_{\rm c},y_{\rm c})$ is the [O\,{\sc iii}] S\'{e}rsic centroid and $p=0.05''$~pixel$^{-1}$. The innermost radial annulus extends from $r=0$ to one PSF FWHM, $r=0.1653''$. At larger radii, we construct the concentric annuli with a constant width of half of the PSF FWHM, $\Delta r=0.08265''$. Throughout our analysis, the radial-bin assignment is defined by this geometry, and this bin membership is retained throughout all subsequent metallicity analyses.

\begin{figure}
    \centering
    \includegraphics[width=\columnwidth]{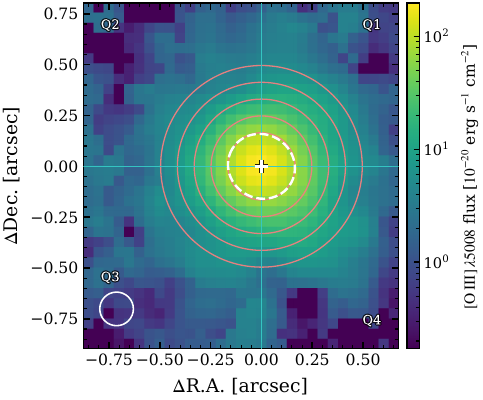}

\caption{
Spatial geometry adopted for the resolved analysis of J0217-0208. The full [O\,{\sc iii}] $\lambda5008$ flux map is shown on a logarithmic color scale. The pink circles mark the five radial-bin boundaries, while the cyan lines divide the galaxy into four azimuthal quadrants. The white cross marks the adopted center of the radial analysis, and the dashed white ellipse shows the best-fitting [O\,{\sc iii}]$\lambda5008$ S\'{e}rsic profile at one effective radius ($R_{\rm e}=0.1673''$, $q=b/a=0.937\pm0.003$). The white circle in the lower-left corner indicates the effective PSF FWHM ($0.1653''$).
}

    \label{fig:spatial_geometry}
\end{figure}

Figure~\ref{fig:spatial_geometry} summarizes the spatial framework used throughout this work. The [O\,{\sc iii}]
$\lambda5008$ full flux map is shown together with the adopted S\'{e}rsic center, the circular radial-bin boundaries, and the effective PSF. We performed the analysis in three ways, directly spaxel-by-spaxel basis, from stacked spectra in the concentric radial bins, and azimuthally. For the azimuthal analysis, we divided the spaxels into the four different quadrants to test for azimuthal variations and allow us to assess whether the global radial abundance behaviour is a coherent property of the galaxy or is dominated by a localized spatial structure.

\begin{figure*}[t]
    \centering
    \includegraphics[width=\textwidth]{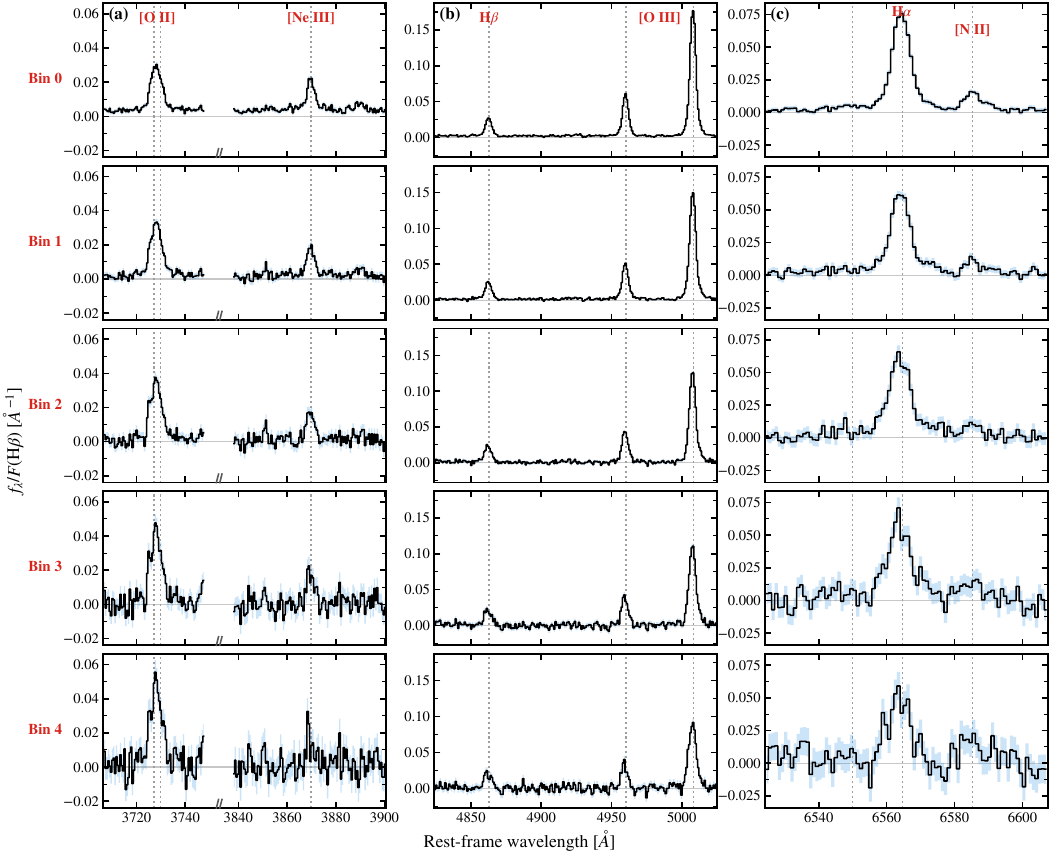}
    \caption{
Stacked rest-frame optical spectra of J0217 extracted from the five concentric radial bins defined in Figure~\ref{fig:spatial_geometry}, ordered from the innermost (top) to the outermost (bottom) bin. The left column shows the spectral regions containing the  [O\,{\sc ii}] $\lambda\lambda3727,3730$ doublet and [Ne\,{\sc iii}] $\lambda3869$, the middle column shows H$\beta$ and [O\,{\sc iii}] $\lambda\lambda4960,5008$, and the right column shows the  H$\alpha$+[N\,{\sc ii}]$\lambda\lambda6549,6585$ complex. 
Black curves show the stacked science spectra, while the light-blue shading indicates the corresponding $1\sigma$ uncertainties. The flux density has been normalized by the H$\beta$ flux in each radial bin, to maintain the consistency.}
\label{fig:radial_bin_spectra}
\end{figure*}

We constructed the stacked spectra by summing the flux densities of all the spaxels assigned to each radial bin using the fixed binning geometry described above.  Each spaxel
contributed its full flux to a single bin, without fractional-pixel weighting. At each wavelength, only spaxels with finite fluxes and finite, positive uncertainties
were included. The uncertainty of the stacked spectrum was calculated by adding the corresponding spaxel uncertainties in quadrature,
$\sigma_{\rm stack}(\lambda) =
\left[\sum_i \sigma_i^2(\lambda)\right]^{1/2}$,
using the same contributing spaxels as the flux sum.
We applied this procedure independently to the G235H and G395H cubes. We empirically rescaled the uncertainty spectra of each radial bin and spaxel to match the observed scatter in the line-free continuum regions, particularly accounting for additional noise not captured by quadrature summation, including possible effects of spatial covariance. The resulting stacked radial-bin spectra are shown in Figure~\ref{fig:radial_bin_spectra}.

\subsection{Emission-line measurements}
\label{sec:line_fittings}
We measure the emission-line fluxes from the individual spaxel spectra as well as the stacked spectra of each radial bin defined in  Section~\ref{sec:spatial_geometry}. The emission lines were modelled as Gaussian profiles together with a local linear continuum. We fit [O\,{\sc ii}]~$\lambda\lambda3727,3730$, [Ne\,{\sc iii}]~$\lambda3869$, H$\delta$, H$\gamma$, [O\,{\sc iii}]~$\lambda4364$, H$\beta$,  [O\,{\sc iii}]~$\lambda\lambda4960,5008$, H$\alpha$, and [N\,{\sc ii}]~$\lambda\lambda6549,6585$.
Isolated lines were modelled with a single Gaussian, while closely-spaced lines ([O\,{\sc ii}], H$\alpha$ and [N\,{\sc ii}]) were fitted simultaneously as multiple Gaussians over a joint continuum. For the [O\,{\sc iii}]$\lambda\lambda4960,5008$ doublet, we imposed a common redshift and line width and fixed flux ratio $F_{5008}/F_{4960}=2.98$. Similarly, the H$\alpha$+[N\,{\sc ii}] complex is fitted with a common redshift and intrinsic velocity dispersion, with the  [N\,{\sc ii}]$\lambda\lambda6549,6585$ doublet ratio fixed to its theoretical value of 3:1. These intrinsic fixed ratios are set by the corresponding atomic transition probabilities \citep{StoreyZeippen2000, OsterbrockFerland2006}.

\begin{figure*}[t]
    \centering
    \includegraphics[width=\textwidth]{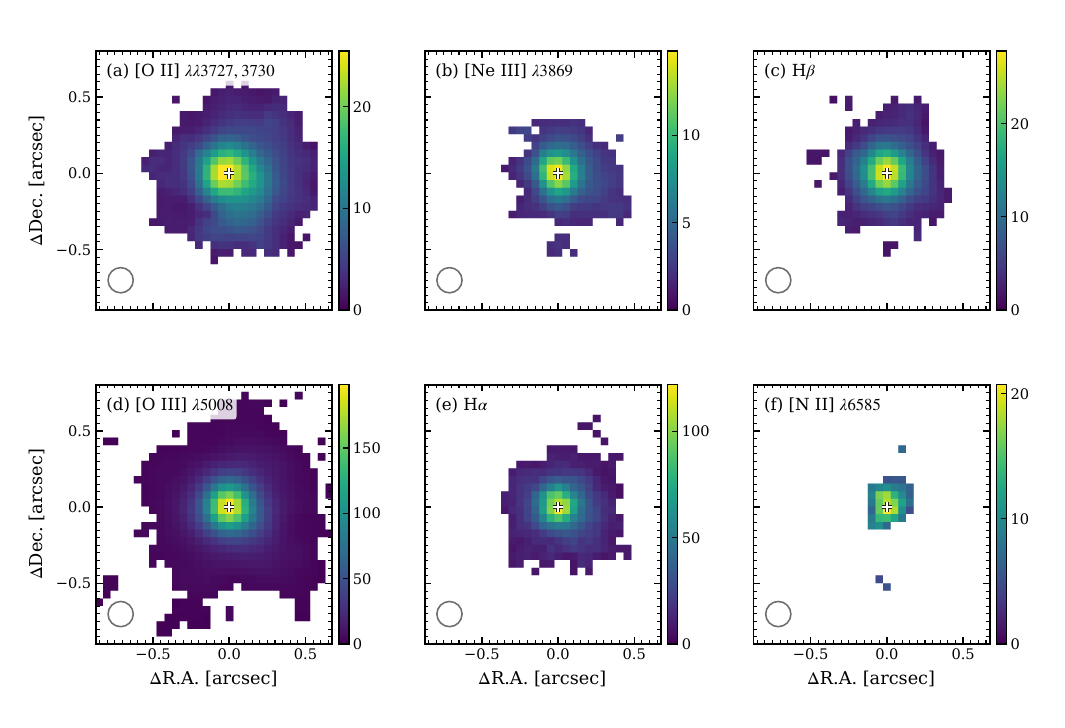}
    \caption{
    Spatially resolved emission-line maps of J0217-0208 (${\rm S/N}\geq3$). From left to right, the top row shows the [O\,{\sc ii}] $\lambda\lambda3727,3730$, [Ne\,{\sc iii}] $\lambda3869$, and  H$\beta$ emission, while the bottom row shows [O\,{\sc iii}] $\lambda5008$, H$\alpha$, and [N\,{\sc ii}] $\lambda6585$. The white cross mark is the adopted galaxy centre, along with the PSF circle at the bottom left of each map. The color bars indicate the integrated emission-line fluxes in units of $10^{-20}$ erg s$^{-1}$ cm$^{-2}$.
}
    \label{fig:emission_line_maps}
\end{figure*}

Because [O\,{\sc iii}]~$\lambda5008$ provides the highest S/N spatially resolved nebular line, we first fit this line and then use the resulting local redshift and instrument-corrected velocity width to guide the fits of the weaker transitions in the same spaxel. The line centroids were allowed to vary by approximately
$\pm130$--$215\,\mathrm{km\,s^{-1}}$ around the local
[\ion{O}{3}] redshift, except for H$\alpha$+[N II] complex($\pm4\,\mathrm{km\,s^{-1}}$). The observed widths were generally constrained to 70--170\% of the
[\ion{O}{3}]-guided values (90--150\% for
[\ion{O}{3}] $\lambda4364$), with the instrumental
width imposed as a lower limit. Parameter uncertainties are estimated via Monte-Carlo
perturbations of the spectra according to the error spectra.
We use 500 realizations for the spaxel fits, except for the [\ion{O}{2}] doublet, for which we use 1500.
We adopt half of the 16th--84th percentile interval
of the distribution of remeasured values as the $1\sigma$ uncertainty for all the quantities or
physical properties calculated throughout this analysis. The resulting spatially resolved emission-line flux maps are shown in Figure~\ref{fig:emission_line_maps}, which illustrate the spatial extent of the main transitions entering our further analyses. In these maps, we show the spaxels satisfying an adopted ${\rm S/N}\geq3$ detection criterion. All maps are presented on the common PSF-homogenized spatial grid described in Section~\ref{sec:PSF}. 

The same fitting process and detection criteria were applied to both the individual spaxels and the stacked spectra extracted from the five radial bins defined in Section~\ref{sec:spatial_geometry}. 
The auroral [O \,{\sc iii}]~$\lambda4364$ line is detected in only the central regions of J0217 and is used in the inner spaxels and bins to derive electron-temperature metallicity measurements that are compared to the strong-line metallicities, as described in Section~\ref{sec:direct_te}. We additionally detect H8+He\,{\sc i}~$\lambda3890$ and [Ne\,{\sc iii}]~$\lambda3969$+H$\epsilon$ in the central bins, but these features were not used in the quantitative abundance analysis, and are not shown in the figure.

\subsection{Dust attenuation and line ratios}
\label{sec:dust}
Using the emission-line fittings described above, we next corrected the line fluxes and ratios for dust reddening before deriving metallicities. We estimated the color excess from the observed H$\alpha$/H$\beta$ ratio as 
\begin{equation}
E(B-V) =
\frac{2.5}
{k_{\mathrm{H}\beta}-k_{\mathrm{H}\alpha}}
\log_{10}
\left[
\frac{(\mathrm{H}\alpha/\mathrm{H}\beta)_{\mathrm{obs}}}
{(\mathrm{H}\alpha/\mathrm{H}\beta)_{\mathrm{int}}}
\right],
\end{equation}
where we adopted the \citet{Calzetti2000} attenuation law and an intrinsic Case-B ratio of $(\mathrm{H}\alpha/\mathrm{H}\beta)_{\mathrm{int}}=2.86$.
We required both Balmer lines to be detected at S/N $\geq3$, and the same procedure was applied independently to the individual spaxels and radially-binned spectra. 
The dust-corrected strong-line ratios used to derive the gas-phase metallicities are defined in  Table~\ref{tab:line_ratios} and are discussed further in Section~\ref{sec:metallicity}.
Uncertainties in $E(B-V)$ and the derived line ratios were propagated using the Monte Carlo realizations of the measured line fluxes, with the $1\sigma$ uncertainty defined as half of the 16th-84th percentile interval.

\begin{table}
    \centering
    \caption{Strong-line ratios used in the metallicity analysis.}
    \label{tab:line_ratios}
    \begin{tabular}{lc}
        \hline
        Ratio & Definition \\
        \hline
        O3 &
        $[\mathrm{O\,III}]\,\lambda5008/\mathrm{H}\beta$ \\[2pt]

        O2 &
        $[\mathrm{O\,II}]\,\lambda\lambda3727,3730/\mathrm{H}\beta$ \\[2pt]

        R23 &
        $\left([\mathrm{O\,III}]\,\lambda5008 +
        [\mathrm{O\,II}]\,\lambda\lambda3727,3730\right)/\mathrm{H}\beta$ \\[2pt]

        O32 &
        $[\mathrm{O\,III}]\,\lambda5008/
        [\mathrm{O\,II}]\,\lambda\lambda3727,3730$ \\
        \hline
    \end{tabular}
\end{table}

\subsection{Gas-phase metallicity analysis}
\label{sec:metallicity}
We measured the gas-phase oxygen abundance using two distinct approaches: empirical strong-line calibrations and the direct electron-temperature ($T_{\mathrm{e}}$) method. 

\subsubsection{Strong-line metallicities}
\label{sec:strongline_metallicity}

From the dust-corrected ratios defined in Table~\ref{tab:line_ratios}, we inferred the gas-phase oxygen $Z \equiv 12+\log(\mathrm{O/H})$ abundance, using the empirical calibrations of \citet{Sanders2026}, relevant for high redshift galaxies. We constrained the metallicity by simultaneously fitting to O3, O2, R23, and O32 over the calibrated range $7.3 \leq 12+\log(\mathrm{O/H}) \leq 8.6$ from \citet{Sanders2026}. The best-fitting values were produced by minimizing 
\begin{equation}
\chi^{2}(Z) =
\sum_{i}
\frac{
\left[\mathcal{R}_{i,\mathrm{obs}}-
\mathcal{R}_{i,\mathrm{cal}}(Z)\right]^{2}
}{
\sigma_{i,\mathrm{obs}}^{2}
+
\sigma_{i,\mathrm{int}}^{2}
},
\end{equation}

where $\mathcal{R}_{i}$ denotes the logarithmic strong-line ratios and $\sigma_{i,\mathrm{int}}$ is the intrinsic scatter of the corresponding calibration. This method is used for deriving the metallicity in both individual spaxels and in the stacked radial bins. We also applied four alternative strong-line calibrations to the same stacked radial-bin spectra to assess the dependence of the inferred metallicity gradient on the
adopted calibration. This comparison is presented in Appendix~\ref{app:alternative_calibrations}.

H$\alpha$ and  H$\beta$ were detected with ${\rm S/N}\geq3$ in the first five radial bins, allowing the line ratios to be dust corrected and then metallicities are calculated using these dust corrected strong-line ratios in the stacked spectra of these bins. We therefore restrict the radial metallicity analysis to only these five bins where we were able to get the H$\alpha$ and  H$\beta$ with significant detection. Similarly, for the individual spaxels, we used only those where all the detections maintain ${\rm S/N}\geq3$. The resolved line ratios and metallicity map are presented in Section~\ref{sec:metallicity_results}.

\subsubsection{Direct electron-temperature abundances}
\label{sec:direct_te} 

In addition to the strong-line metallicities, the detection of the temperature sensitive [O\,{\sc iii}] $\lambda4364$ auroral line allows us to do an independent calculation for the gas-phase oxygen abundance using the direct electron-temperature  ($T_{\rm e}$) method \citep{OsterbrockFerland2006}. We apply this method to both the individual spaxels and to the spectra stacked within the radial bins defined in Section~3.1. The calculations used the dust-corrected [\ion{O}{2}]~$\lambda\lambda3727,3730$,
[\ion{O}{3}]~$\lambda4364$, H$\beta$, and
[\ion{O}{3}]~$\lambda5008$ fluxes. We restricted the analysis to spatial elements (spaxels and bins)  with $\mathrm{S/N}\geq3$ in [\ion{O}{3}]~$\lambda4364$.

We calculated the physical conditions and ionic abundances using the \textsc{PyNeb} package \citep{Luridiana2015}. The electron density, $n_{\rm e}$, is inferred from the [\ion{O}{2}]~$\lambda3730/\lambda3727$ doublet ratio, while the temperature of the high-ionization zone, $T_{\rm e}(\mathrm{O}^{2+})$, is obtained from the [\ion{O}{3}]~$\lambda4364/\lambda5008$ ratio at that density. For the low-ionization zone, we adopted the relation of \citet{Campbell1986}, also used by \citet{Sanders2026},
\begin{equation}
T_{\rm e}(\mathrm{O}^{+})
=0.7\,T_{\rm e}(\mathrm{O}^{2+})+3000~\mathrm{K}.
\label{eq:te_temperature_relation}
\end{equation}
We updated the  [\ion{O}{2}]-based density at the inferred $T_{\rm e}(\mathrm{O}^{+})$ and iterated the density and temperature calculations until the convergence. For the oxygen atomic calculations, we used the $\mathrm{O}^{+}$ collision strengths of \citet{Kisielius2009} and the $\mathrm{O}^{2+}$ collision strengths of \citet{AggarwalKeenan1999}, matching the atomic data choices to those of \citet{Sanders2026} whose strong-line calibrations we employ.

Using the converged conditions, we derived the ionic abundance $\mathrm{O}^{2+}/\mathrm{H}^{+}$ from
[\ion{O}{3}]~$\lambda5008$/H$\beta$ at
$T_{\rm e}(\mathrm{O}^{2+})$, and
$\mathrm{O}^{+}/\mathrm{H}^{+}$ from the
[\ion{O}{2}]~$\lambda\lambda3727,3730$/H$\beta$ ratio at
$T_{\rm e}(\mathrm{O}^{+})$, using the temperature- and density- dependent emissivities from \texttt{PyNeb}. Assuming that neutral oxygen and higher ionization stages make negligible contributions within the ionized gas, we estimated 
\begin{equation}
\frac{\mathrm{O}}{\mathrm{H}}
\simeq
\frac{\mathrm{O}^{+}}{\mathrm{H}^{+}}
+
\frac{\mathrm{O}^{2+}}{\mathrm{H}^{+}},
\label{eq:direct_oxygen_abundance}
\end{equation}
following the usual two ionization-zone approximation \citep{OsterbrockFerland2006}. We report the abundance as $12+\log(\mathrm{O/H})$ and estimate its uncertainty from the Monte Carlo realizations. The resulting measurements are presented in Section~\ref{sec:direct_metallicity_results}, and their dependence on the adopted physical assumptions is discussed in Section~\ref{sec:metallicity_systematics}.

\subsubsection{Radial profiles and metallicity-gradient fitting}
\label{sec:gradient_fit}
For constructing the radial profile from the spaxels, we calculated the equal-weight arithmetic mean  metallicity of the valid spaxels within each of the same five radial bins. The uncertainty on each mean was propagated from the individual spaxel metallicity uncertainties as $\sigma_{\langle Z\rangle}=
\left(\sum_i \sigma_{Z,i}^{2}\right)^{1/2}/N$. This made possible a spaxel-based radial profile that can be compared directly with the metallicities inferred from the stacked radial-bin spectra. 

We quantified the metallicity gradient by fitting 
\begin{equation}
Z(r) = Z_{0} + \nabla_{Z}\,r,
\end{equation}
where $r$ is the proper galactocentric radius in kpc and $\nabla_{Z}$ is expressed in dex~kpc$^{-1}$.  
The five radial points were fitted using unweighted
linear regression. The metallicity uncertainties were propagated into the gradient uncertainty through 5000
Monte Carlo realizations, in which the radial
metallicities were perturbed according to their
individual $1\sigma$ errors and the gradient was refitted each time.
The spaxel-based and stacked radial bin measurements and their corresponding gradients are presented in Section~\ref{sec:metallicity_results}. For the azimuthal analysis, we applied the same procedure separately to the four quadrants, calculating the mean spaxel metallicity within each radial annulus and fitting the resulting radial profiles using unweighted linear regression.

\subsection{Spatially Resolved Ionization Diagnostics}
\label{sec:ionization_methods} 
We examined the ionization conditions of J0217 using
the classical [\ion{N}{2}] Baldwin--Phillips--Terlevich
(BPT) diagram \citep{Baldwin1981} and the auroral-line
diagnostics of \citet{Mazzolari2024Diagnostics}, where we used the dust-corrected emission-line fluxes from Section~\ref{sec:line_fittings}, measured separately for individual spaxels and stacked radial-bin spectra.
The diagnostic ratios were calculated from the single-component emission-line fits, without separating the narrow and broad kinematic components.
The adopted ratios and diagnostic boundaries are presented in Figures~\ref{fig:j0217_bpt} and~\ref{fig:Mazzolari_AGN}.

\subsection{Emission- and absorption- line kinematic analysis}
\label{sec:outflow_kinematics}

We searched for kinematic signatures of outflowing gas using rest-frame optical nebular lines and the resonant Mg\,\textsc{ii}\,$\lambda\lambda2796,2803$ doublet. Following recent studies of ionized outflows with JWST
\citep[e.g.,][]{Carniani2024,Lamperti2024,Xu2025,
SaldanaLopez2025,RodriguezDelPino2026,MarquesChaves2026},
we decomposed the nebular emission-line profiles into
narrow and broad Gaussian components in the stacked central radial-bin spectra.

We fitted the [O\,\textsc{iii}]\,$\lambda\lambda4960,5008$ doublet and the H$\alpha$+[N\,\textsc{ii}] complex independently. For the [O\,\textsc{iii}] doublet, the two transitions shared a common redshift and Gaussian width within each kinematic 
component, with the flux ratio fixed to 
$F_{5008}/F_{4960}=2.98$ \citep{StoreyZeippen2000}. For the H$\alpha$+[N\,\textsc{ii}] complex, we included 
narrow and broad Gaussian components for both H$\alpha$ 
and the [N\,\textsc{ii}]\,$\lambda\lambda6549,6585$ doublet, 
with the [N\,\textsc{ii}] flux ratio fixed to 
$F_{6585}/F_{6549}=3$ in each kinematic component. The initial parameters and fitting bounds were guided by 
the single-component [O\,\textsc{iii}] fits as initial anchor and the kinematics of the [O\,\textsc{iii}] and H$\alpha$+[N\,\textsc{ii}] complexes were not tied to each other, they were independently fitted.

We assessed the statistical preference for the additional 
broad components using the Bayesian information criterion 
(BIC; \citealt{Schwarz1978}), calculated as 
$\mathrm{BIC}=\chi^2+k\ln N$, where $k$ is the number of free 
parameters and $N$ is the number of fitted spectral pixels. 
We define
\begin{equation}
\Delta\mathrm{BIC}=
\mathrm{BIC}_{\rm narrow}-\mathrm{BIC}_{\rm narrow+broad},
\end{equation}
where positive values favor the model with additional 
broad emission. For the H$\alpha$+[N\,\textsc{ii}] complex, 
we separately assessed the statistical significance of adding broad H$\alpha$ and broad [N\,\textsc{ii}] emission. 
We considered a broad component to be significantly
detected when $\Delta\mathrm{BIC}>10$ and its integrated
flux had $\mathrm{S/N}\geq3$, similar to the criteria
adopted in previous JWST studies
\citep[e.g.,][]{Carniani2024,RenW2025}. We also accounted for instrumental broadening when deriving the intrinsic velocity dispersions. Parameter uncertainties 
were estimated from Monte Carlo realizations, following the uncertainty convention described in 
Section~\ref{sec:line_fittings}. We measured the intrinsic velocity dispersions, the broad-component velocity offset relative to the narrow component, and the broad flux fraction is defined as,
\begin{equation}
f_{\rm broad}=
\frac{F_{\rm broad}}{F_{\rm narrow}+F_{\rm broad}}.
\end{equation}
The results are presented in Section~\ref{sec:outflow_results}.

We also modeled Mg\,\textsc{ii}\,$\lambda\lambda2796,2803$ emission and absorption, covered by the G235H grating. The central spaxels of J0217 display Mg\,\textsc{ii} in both emission and absorption, motivating a simultaneous fit to account for emission filling to constrain the absorption line kinematics \citep{Prochaska2011,Kehoe2025}. Following and adapting the parameterization of \citet{Kehoe2025}, we fitted a local continuum and four Gaussian components, consisting of one emission and one absorption component for each member of the doublet. The emission pair shared a common velocity offset and width, while the absorption pair also had tied kinematic parameters. We adopted the following bounds on the emission and absorption flux ratios:
\begin{equation}
0.8\leq\frac{F^{\rm em}_{2796}}{F^{\rm em}_{2803}}\leq2.7,
\qquad
1\leq\frac{|F^{\rm abs}_{2796}|}{|F^{\rm abs}_{2803}|}\leq2.
\end{equation}
The latter interval spans the saturated-to-optically thin limits for the absorption doublet, and the absorption fluxes are reported as positive values of the integrated continuum deficit.
The bounds on the emission are also set to span the range from the optically thick to thin cases \citep{chisholm2020}.

For each radial bin, we adopted the
[\ion{O}{3}]~$\lambda5008$ redshift as the systemic velocity reference. The intrinsic Gaussian widths of both the Mg\,\textsc{ii}
emission and absorption components were tied to the intrinsic [\ion{O}{3}]~$\lambda5008$ velocity dispersion measured in the same bin,
accounting for the instrumental broadening at the Mg\,\textsc{ii} wavelengths. Uncertainties were estimated using the same convention we have been following as described in Section~\ref{sec:line_fittings}. We found consistent results when applying this Mg\,\textsc{ii} decomposition to the central individual spaxels, but only present the higher-S/N results from the stacked spectra in Section~\ref{sec:outflow_results}.

\section{Results}
\label{sec:results}
\subsection{Spatially resolved strong-line ratios and the gas-phase metallicity gradient}
\label{sec:metallicity_results}
\begin{figure*}[t]
    \centering
    \includegraphics[width=\textwidth]
    {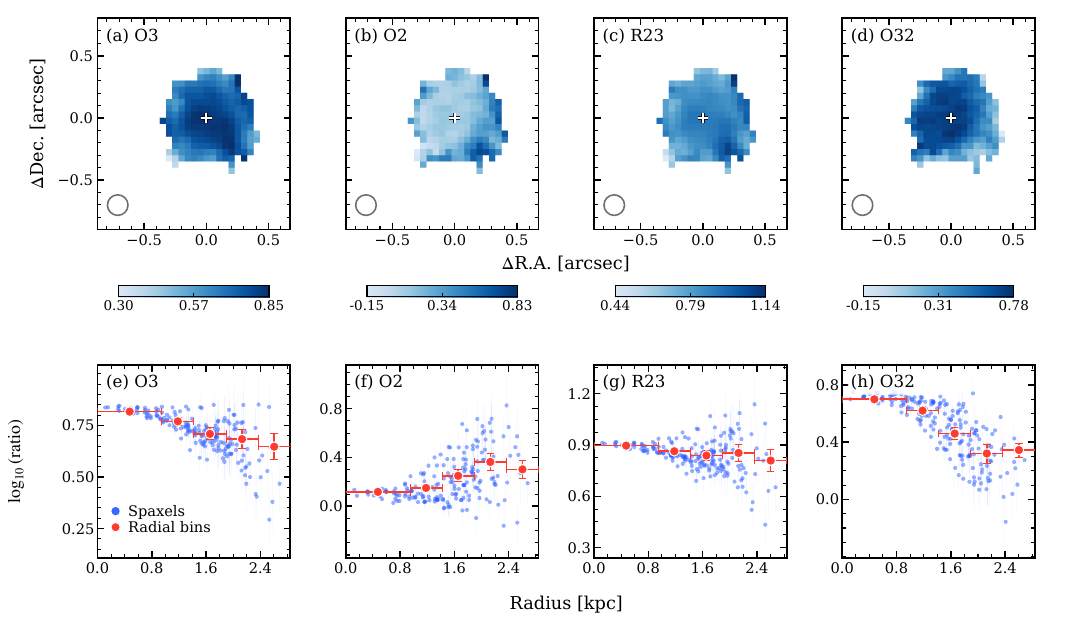}
    \caption{
    Spatially resolved strong-line ratios used in the gas-phase
    metallicity analysis of J0217-0208. The top row shows maps of the logarithmic dust-corrected ratios O3, O2, $R_{23}$, and O32, restricted to spaxels satisfying the common four-ratio selection The bottom row shows the corresponding ratios as a function of projected galactocentric radius. Blue points represent individual spaxels, while red points show measurements obtained independently from spectra stacked within the
    radial bins. Vertical error bars show the $1\sigma$ uncertainties, while the horizontal error bars on the stacks indicate the radial extent of each annulus.
    }
    \label{fig:strong_line_ratios}
\end{figure*}

In the top row of Figure~\ref{fig:strong_line_ratios}, we present spatial maps of the four dust-corrected line ratios O3, O2, R23, and O32 from which we derive the metallicities. 
We find clear coherent radial trends in these metallicity-sensitive line ratios, implying that a non-zero metallicity gradient is present. The individual spaxel measurements and the values from the stacked radial bin spectra display consistent radial behavior. O3 and O32 decrease with increasing radius, whereas O2 increases. R23 shows a weaker radial trend comparatively, only shallowly decreasing with increasing radius.

A qualitative interpretation of these trends can be understood through the shapes of the adopted strong-line calibrations that relate these ratios to metallicity. O3 and R23 are double-valued functions of oxygen-abundance, with turnovers near $12+\log(\mathrm{O/H})\simeq8.0$. These two ratios decrease toward both higher and lower metallicities from that peak, such that our observed trend of decreasing O3 with increasing radius alone cannot distinguish between a positive or negative metallicity gradient. The broad turnover of R23 limits its abundance sensitivity near that peak. However, O2 rises with increasing oxygen abundance monotonically, while O32 decreases. The observed trends in the combination of all four line ratios therefore favor increasing oxygen abundance with increasing galactocentric radius, i.e., a positive metallicity gradient.
The behavior of O3 and R23 suggests that the central metallicity is near the peak of these double-valued ratios ($12+\log(\mathrm{O/H})\simeq8.0$) and that the maximum metallicity reached in the outskirts remains sub-solar, otherwise R23 would be seen to significantly decrease. O32 is also sensitive to the ionization parameter ($U$) \citep{KewleyDopita2002,Scholte2025}, which is found to strongly anti-correlate with gas-phase metallicity 
\citep{perezmontero2014,sanders2020}. The observed decrease in O32 with increasing radius is therefore consistent with both decreasing ionization parameter and increasing metallicity. Radial profiles of three additional strong-line ratios (N2, O3N2, and Ne3O2) are presented in 
Figure~\ref{fig:additional_ratios}, and their trends are also consistent with a positive metallicity gradient.

Now, given the spatial behavior of the strong-line diagnostics and individually shown their maps and stacked radial bins points on the scatter plots in the bottom panel of Figure~\ref{fig:strong_line_ratios}, we next applied them simultaneously to infer the metallicity for all the individual spaxels and independently for the stacked radial bins spectra. 

\begin{figure*}[t]
    \centering
    \includegraphics[width=\textwidth]
    {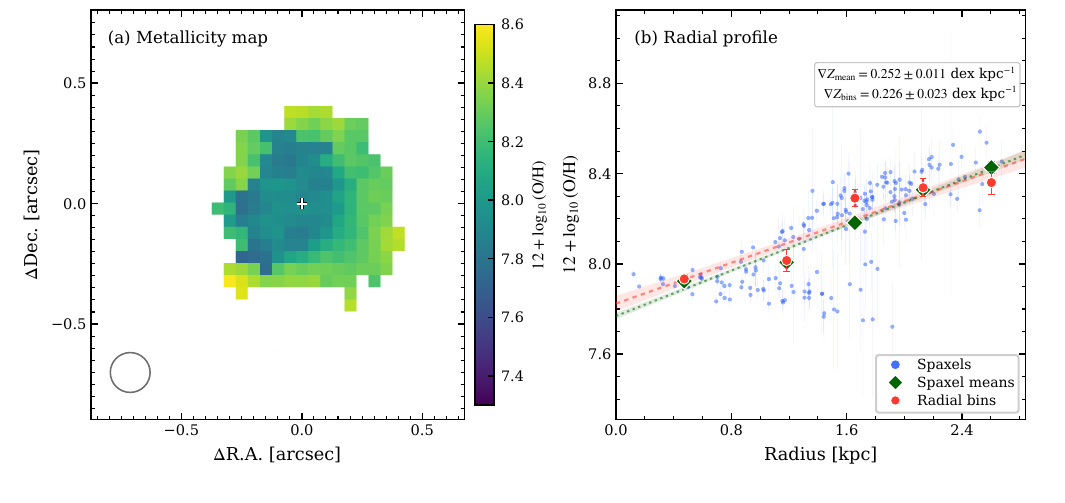}
    \caption{Spatially resolved gas-phase metallicity of J0217-0208 derived from simultaneously fitting the strong-line ratios O3, O2, R23, and O32. The left panel shows the 2D map of  $12+\log({\rm O/H})$. The right panel shows the corresponding metallicity as a function of projected galactocentric radius. Blue data points show the metallicities from individual spaxels, green diamonds show the equal weighted mean metallicity of the pixels within each radial annulus, and red circles show the metallicities inferred from stacked spectra within the same radial bins. The dotted green and dashed red lines show the linear fits to the mean-pixel and direct radial-bin profiles. The shaded green and red regions show the 16th--84th percentile uncertainty intervals
    of the corresponding fitted lines, derived from 5000 Monte Carlo realizations. The gray circle in the lower-left corner of the metallicity map indicates the PSF FWHM.
 }
    \label{fig:metallicity_gradient}
\end{figure*}

The left panel of Figure~\ref{fig:metallicity_gradient} presents the spatial map of the gas-phase oxygen abundance derived from simultaneously fitting the strong line ratios presented above, displaying a clear trend of higher metallicities in the outskirts relative to the galaxy center.
The right panel displays metallicity as a function of galactocentric radius for both the individual spaxels and the stacked spectra in radial bins.
Following the gradient fitting procedure described in Section~\ref{sec:gradient_fit}., the resulting gas-phase oxygen-abundance distribution profile for the mean of the spaxels give 
\[
\nabla Z_{\rm mean}
=0.252\pm0.011~\mathrm{dex\,kpc^{-1}},
\] 
while the profile obtained from the stacked radial-bin spectra gives 
\[
\nabla Z_{\rm stack}
=0.226\pm0.023~\mathrm{dex\,kpc^{-1}}.
\]
We thus confirm the presence of strongly positive gradient slope with a significance of $\approx10\sigma$, with metallicity ranging from $\approx0.2 Z_\odot$ at the center to $\approx0.5 Z_\odot$ at a radius of 2 kpc.

\begin{figure}[t]
    \centering
    \includegraphics[width=\columnwidth]{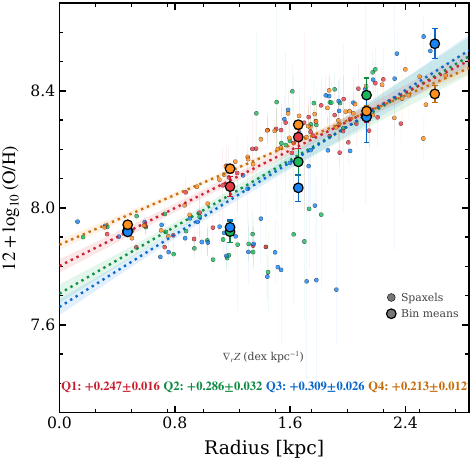}
    \caption{Radial gas-phase metallicity profiles in the four azimuthal quadrants of J0217-0208, defined in Figure~\ref{fig:spatial_geometry}. Colored small circles show individual spaxel metallicities, while larger circles show the mean metallicities within the five radial annuli in each quadrant. Dotted lines represent unweighted linear fits to the radial-bin means, and the shaded regions indicate the 16th--84th percentile uncertainty intervals. The fitted gradients and their $1\sigma$ uncertainties are indicated at the bottom of the panel.}

    \label{fig:quadrant_metallicity}
\end{figure}

To examine whether the positive metallicity gradient is driven by a particular region of the galaxy, we also constructed radial metallicity profiles separately for the four azimuthal quadrants defined in Figure~\ref{fig:spatial_geometry}. As shown in Figure~\ref{fig:quadrant_metallicity}, all four quadrants exhibit positive gradients, with slopes of $+0.247\pm0.016$, $+0.286\pm0.032$, $+0.309\pm0.026$, and $+0.213\pm0.012$ dex kpc$^{-1}$ for Q1, Q2, Q3, and Q4, respectively. Although the slopes vary slightly between quadrants, the mean radial 
metallicity profiles are significantly positive in all four sectors, indicating that the overall positive gradient is not driven by a single region of the galaxy. However, some individual spaxels in Q2 and Q3 
exhibit lower metallicities at intermediate radii 
($r\lesssim2$~kpc), deviating from the overall radial trend. While the spatial distribution of ratio O3 is relatively symmetric, azimuthal variations are apparent in ratios O2 and O32 
(Figure~\ref{fig:strong_line_ratios}), which favor the lower-metallicity solutions in these regions. Given the 
degeneracy between the upper and lower branches of the strong-line calibrations, it is difficult to establish the 
significance of these localized metallicity variations.

A significant positive metallicity gradient is also recovered using four alternate choices for the set of strong-line calibrations, indicating that the presence of a strongly inverted gradient in J0217 is not dependent on our choice of calibrations. The resulting metallicity profiles and gradient measurements are presented in Appendix~\ref{app:alternative_calibrations} 
(Figure~\ref{fig:alternative_calibrations}), and the implications for comparisons with literature measurements are discussed 
in Section~\ref{sec:gradient_comparison}.

\subsection{Direct electron-temperature abundances and comparison with strong-line diagnostics} 
\label{sec:direct_metallicity_results}
 
\begin{figure*}[!tp]
    \centering
    \includegraphics[width=\textwidth]
    {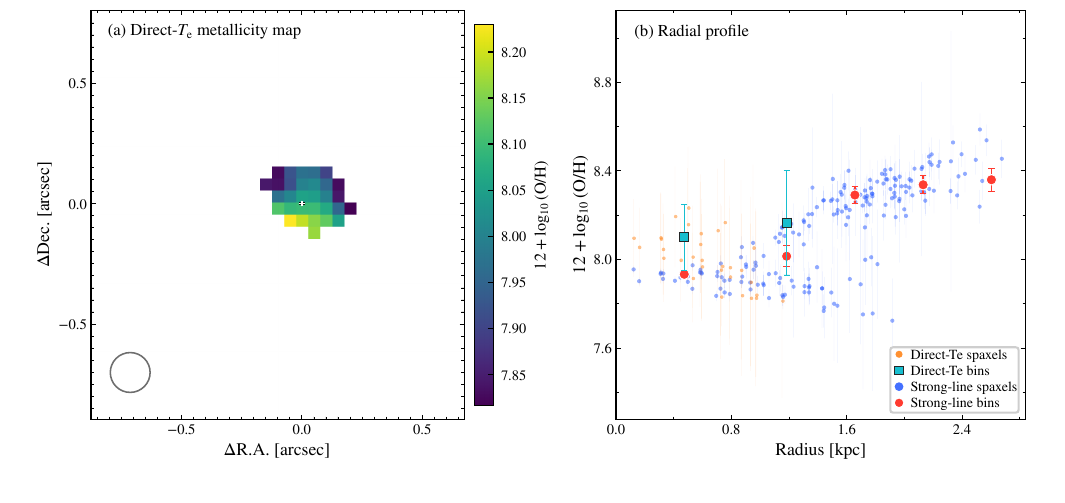}
    \caption{
    Spatially resolved direct electron-temperature oxygen
    abundances in J0217 compared with strong-line metallicity measurements.
    (a) Map of $12+\log(\mathrm{O/H})_\mathrm{direct}$ for spaxels satisfying
    $\mathrm{S/N}\geq3$ for [\ion{O}{3}]~$\lambda4364$.
    The white cross marks the adopted galaxy centre, and
    the circle indicates the common PSF FWHM of $0.1653''$.
    (b) Oxygen abundance as a function of projected
    galactocentric radius. Orange circles show individual spaxel direct metallicities, while cyan squares show direct metallicity
    inferred from spectra stacked within the two innermost
    radial bins.  For comparison, blue and red
    circles show the corresponding strong-line metallicities
    measured from individual spaxels and stacked radial
    bins, respectively.
    }
    \label{fig:direct_te_map_radialprofile}
\end{figure*}

 We use the [\ion{O}{3}]~$\lambda4364$ detections to examine the
oxygen abundance with the direct method described in
Section~\ref{sec:direct_te}. 
An integrated direct-method oxygen abundance of $12+\log(\mathrm{O/H})=8.20^{+0.15}_{-0.11}$ was previously reported for J0217 by \citet{Harikane2025}, based on the integrated spectrum derived from the same JWST/NIRSpec IFU data cubes used in this analysis. Here, we examine the spatially resolved measurements. The [\ion{O}{3}]~$\lambda4364$ auroral line is detected at $\mathrm{S/N}\geq3$ in approximately 30 spaxels in the central kpc and in the two innermost stacked radial-bin spectra, with $\mathrm{S/N}=6.2$ and $3.1$ in bins 0 and 1, respectively (Figure~\ref{fig:appendix_auroral_spectra}). These two bins extend to a projected radius of $1.42$~kpc, corresponding to approximately half the radial extent of 
the strong-line metallicity profile.
Figure~\ref{fig:direct_te_map_radialprofile} shows the direct-method abundance map on the left and radial scatter profile on the right, comparing direct method metallicities with those derived from the strong-line calibrations. 

The individual spaxel direct metallicities exhibit substantial scatter and do not establish a clear radial trend, though they also span only a small radial range. The stacked spectra yield $12+\log(\mathrm{O/H})_\mathrm{direct}=8.10\pm0.15$ and $8.17\pm0.24$ in two inner bins, respectively. The nominal abundance is therefore higher in the second bin, but the difference is smaller than its uncertainty and hence the direct metallicity trend over this limited radial range is consistent with both our positive strong-line gradient and a flat slope. We consequently do not adopt a metallicity gradient from the direct-method.

Table~\ref{tab:metallicity_comparison} compares the strong-line and Direct-$T_{\rm e}$ oxygen abundances derived from the same stacked spectra in the two innermost radial bins. The direct method values are higher by approximately 0.15~dex, than the strong-line inferences in the same annuli but remain consistent at the $\lesssim1\sigma$ level.
This agreement suggests that our adopted set of strong-line calibrations \citep{Sanders2026} is appropriate for this galaxy. To analyze the differences between the two metallicity maps, Figure~\ref{fig:appendix_metallicity_comparison} compares the individual common spaxels from both the methods, and find a median difference of $\Delta Z=Z_{\rm strong}-Z_{\rm direct}=-0.079$ dex. Although the overall offset is small, the individual spaxels show scatter, and the larger uncertainties in the direct-method, as it relies on the relatively weak auroral line, making it difficult to determine whether the spatial differences are significant. The magnitude of this offset is smaller than the typical intrinsic scatter in oxygen abundance of the adopted strong-line calibrations \citep{Sanders2026}, again suggesting our choice of strong-line calibrations is reasonable.

Similar comparisons have been made in other JWST IFU studies. \citet{Scholtz2025COS3018} found that strong-line and direct-method abundances in the individual components of COS-3018 agree within the systematic uncertainties of the calibrations. A similar offset was also reported by \citet{Ivey2026} for ID6355 at $z\simeq7.66$, where the integrated strong-line abundance is $0.09$ dex below the direct-method value, although this is not directly equivalent to our spaxel-based median. They also found a nearly flat strong-line gradient but a negative direct-method gradient, and discussed possible effects of AGN ionization on the strong-line measurements and assumptions about electron density in the direct method. For our J0217, though excitation diagnostics do not provide compelling evidence for AGN ionization, although uncertainties associated with the weak [O,{\sc iii}] $\lambda4364$ emission and the assumed temperature structure remain relevant. Similarly, \citet{Kreckel2025} mentioned that low-S/N auroral-line measurements can introduce additional scatter in individual regions, while stacked measurements generally recover metallicity gradients consistent with strong-line estimates. Given the limited radial coverage of our [O,{\sc iii}] $\lambda4364$ detections, the direct-method measurements provide a useful comparison of the central abundances, but cannot independently establish the positive gradient inferred from the strong lines.

\begin{table}[!t]
    \centering

    \caption{
    Gas-phase oxygen abundances derived from strong lines and the direct method in the two innermost radial bins.
    }
    \label{tab:metallicity_comparison}

    {\small
    \renewcommand{\arraystretch}{0.92}
    \begin{tabular*}{\columnwidth}
        {@{\extracolsep{\fill}}lccc@{}}
        \hline
        Bin &
        $r$ (kpc) &
        Strong-line &
        Direct $T_{\rm e}$ \\
        \hline

        0
        & 0.00--0.95
        & $7.93\pm0.02$
        & $8.10\pm0.15$ \\

        1
        & 0.95--1.42
        & $8.01\pm0.05$
        & $8.17\pm0.24$ \\

        \hline
    \end{tabular*}
    }

    \vspace{0.5ex}

    \parbox{\columnwidth}{\small
    \textit{Note.}
    Both abundance columns report $12+\log(\mathrm{O/H})$.
    Abundances are derived from the same stacked spectra in each bin.
    Radii give projected galactocentric intervals in kpc.
    }

\end{table}

\subsection{Constraints on the dominant ionization source}
\label{ionization_results}

\begin{figure}[!t]
    \centering
    \includegraphics[width=\columnwidth]
    {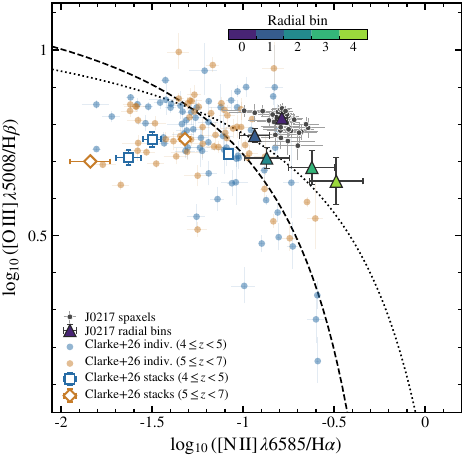}

\caption{[\ion{N}{2}]-BPT diagram for J0217. Dark-gray circles show individual spaxels, while colored triangles show measurements from the five stacked radial bins, ordered from the center outward (bins 0--4), as indicated by the inset colorbar. Blue and orange circles show individual galaxy measurements from
\citet{Clarke2026} at $4\leq z<5$ and $5\leq z<7$, respectively, while open squares and diamonds show the corresponding stacks. Error bars indicate $1\sigma$ uncertainties. The dashed and dotted curves show the boundaries of \citet{Kauffmann2003} and \citet{Kewley2001}, respectively. These local boundaries are shown for reference and are not used to assign a unique excitation class to J0217.}
\label{fig:j0217_bpt}
\end{figure}

Figure~\ref{fig:j0217_bpt} shows the  [\ion{N}{2}]-BPT measurements for the individual spaxels as well as for the five stacked radial bin values. Most spaxels occupy a relatively compact locus at high [\ion{O}{3}]/H$\beta$, and the five stacked measurements lie above the empirical boundary of \citet{Kauffmann2003} separating star-forming galaxies from AGN at $z\sim0$, and several also lie above the \citet{Kewley2001} ``maximum starburst'' boundary. 
However, these boundaries do not cleanly separate star-forming galaxies from AGN at high redshift
\citep{Steidel2016,Sanders2023Excitation,Shapley2025AURORA}.
The individual spaxels with [\ion{N}{2}] detections cluster in a narrow region of parameter space around the stacked spectrum of the innermost bin, while the other stacked spectra trace [\ion{N}{2}] out to larger galactocentric radii. We find a general trend of decreasing [\ion{O}{3}]/H$\beta$ and increasing [\ion{N}{2}]/H$\alpha$ with increasing radius, consistent with expectations for a positive metallicity gradient. These positions relative to the local curves are interpreted and discussed in Section~\ref{sec:ionization_discussion}. 
For comparison, Figure~\ref{fig:j0217_bpt} also shows the individual galaxy and stacked measurements of \citet{Clarke2026} at
$4\leq z<5$ and $5\leq z<7$. The radial-bin measurements of J0217
are systematically offset toward higher [\ion{N}{2}]/H$\alpha$
ratios relative to the stacked measurements of \citet{Clarke2026},
at broadly similar [\ion{O}{3}]/H$\beta$ ratios. The physical implications of this offset are discussed in
Section~\ref{sec:ionization_discussion}.

\begin{figure*}[!t]
    \centering
    \includegraphics[width=\textwidth]
    {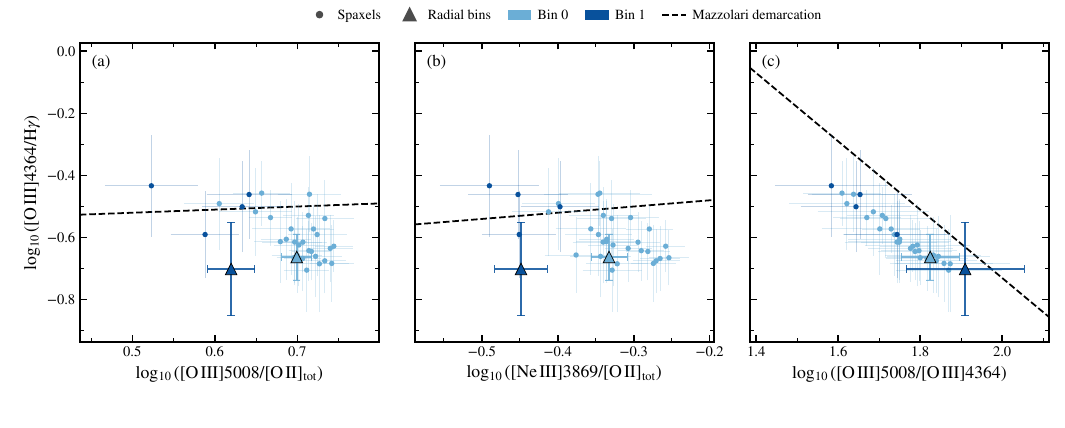}
    \caption{
    Auroral-line excitation diagnostics for J0217, following
    \citet{Mazzolari2024Diagnostics}. The common vertical y-axis is
    $\log_{10}([\mathrm{O\,III}]\,\lambda4364/\mathrm{H}\gamma)$; the horizontal
    coordinates are the logarithms of (a)
    [\ion{O}{3}]~$\lambda5008$/[\ion{O}{2}]$_{\rm tot}$,
    (b) [\ion{Ne}{3}]~$\lambda3869$/[\ion{O}{2}]$_{\rm tot}$, and
    (c) [\ion{O}{3}]~$\lambda5008$/[\ion{O}{3}]~$\lambda4364$.
    [\ion{O}{2}]$_{\rm tot}$ denotes the summed doublet flux.
    Circles show individual spaxels and triangles show measurements
    from stacked spectra. Light and dark blue identify bins 0 and 1,
    respectively. Line fluxes are attenuation corrected, and error bars
    show $1\sigma$ uncertainties. Dashed lines mark the
    published AGN-selection boundaries, points below them do not
    uniquely distinguish stellar from AGN photoionization.}
    \label{fig:Mazzolari_AGN}
\end{figure*}

Figure~\ref{fig:Mazzolari_AGN} presents the three auroral-line excitation diagnostics proposed by \citet{Mazzolari2024Diagnostics}. The stacked spectra covering H$\gamma$ and [\ion{O}{3}]~$\lambda4364$, whose flux ratio enters all three diagnostics, are shown in Figure~\ref{fig:appendix_auroral_spectra}. Owing to the weakness of the auroral line, these diagnostics are 
restricted to the central spaxels and the two innermost radial bins. 
We use these measurements to search for evidence of AGN ionization 
in the central regions of J0217.

Both stacked spectra and the majority of the individual spaxels lie below but close to the \citet{Mazzolari2024Diagnostics} boundaries in all three panels. A handful of spaxels lie nominally above the boundaries in panels (a) and (b) of
Figure~\ref{fig:Mazzolari_AGN}, but their $1\sigma$ uncertainties extend across the demarcations.
Since these diagnostics are one-sided in the sense that only AGN occupy the region above the demarcations while both AGN and star-forming galaxies can occupy the lower region, this result does not rule out AGN ionization in the central spaxels.
Instead, it confirms that we do not find evidence for regions that could only be explained by AGN ionization.
The second radial bin has lower
[\ion{O}{3}]~$\lambda5008$/[\ion{O}{2}] and
[\ion{Ne}{3}]~$\lambda3869$/[\ion{O}{2}] ratios
and a higher
[\ion{O}{3}]~$\lambda5008$/[\ion{O}{3}]~$\lambda4364$
ratio than the central bin, while their [\ion{O}{3}]~$\lambda4364$/H$\gamma$ ratios
overlap within the uncertainties.

These differences are consistent with a higher metallicity in the second bin but do not indicate different ionization mechanisms between the two bins.  Together, the [\ion{N}{2}]-BPT and auroral-line diagnostics provide no compelling evidence for AGN ionization in the central region of J0217-0208, but cannot completely establish that the nebular emission is powered exclusively by star formation.

\subsection{Broad nebular emission and blueshifted \texorpdfstring{Mg\,\textnormal{\textsc{ii}}}{Mg II} absorption}
\label{sec:outflow_results}
\begin{figure*}[!t]
    \centering
    \includegraphics[width=\textwidth]{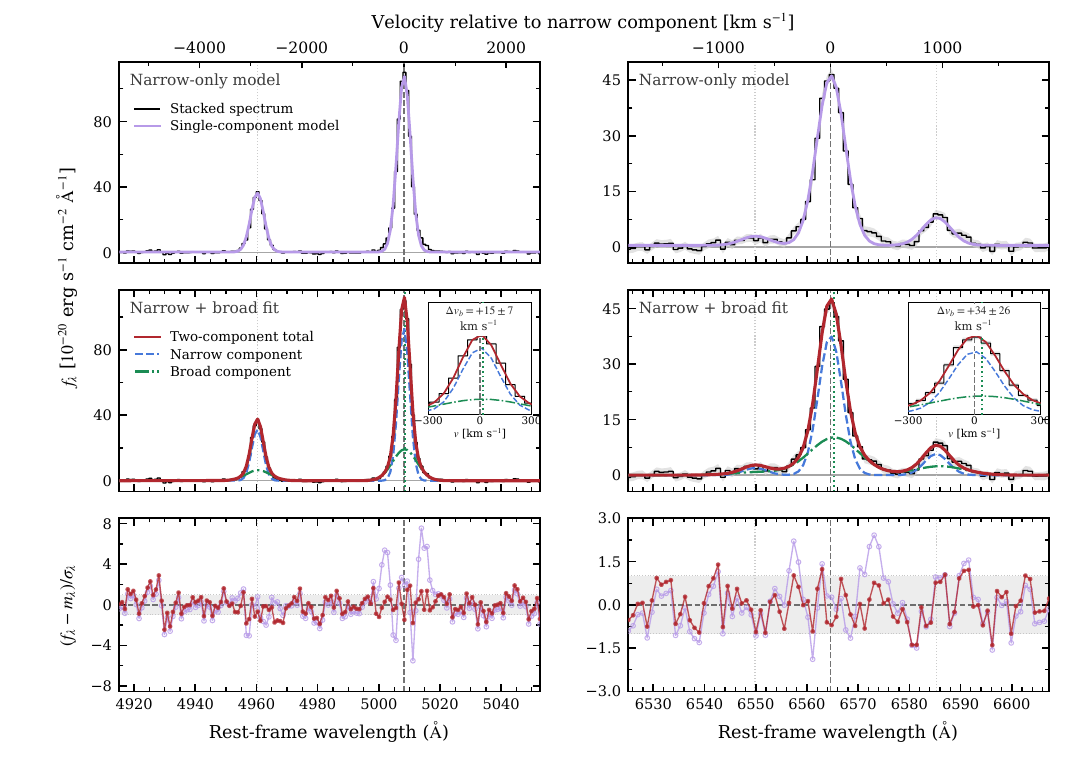}
    \caption{Comparison of narrow-only and narrow+broad Gaussian fits to the G395H stacked spectrum of J0217-0208 in the innermost radial bin
    ($r<0.1653^{\prime\prime}$).
    The left and right columns show
    [\ion{O}{3}]~$\lambda\lambda4960,5008$ and H$\alpha$+[\ion{N}{2}]~$\lambda\lambda6549,6585$,
    respectively. The top row shows the observed spectra (black) and narrow-only models (purple). The middle row shows the narrow+broad fits, including the total models (red), narrow components
    (blue dashed), and broad components(green dash-dotted).  Gray shading in the spectral panels indicates the $1\sigma$ uncertainties. The bottom row compares the residuals of the narrow-only (purple open circles) and narrow+broad (red points) models. The insets show the profiles within
    $\pm300$~km~s$^{-1}$ of the narrow-component centroids, together with the broad-component velocity offsets and their $1\sigma$ Monte Carlo
    uncertainties.
    }
    \label{fig:ha_oiii_broad}
\end{figure*}

The innermost radial bin ($r<0.95$~kpc) is the only bin in which both [O\,\textsc{iii}] and H$\alpha$ satisfy our detection criteria for broad emission. Figure~\ref{fig:ha_oiii_broad} compares the narrow-only and narrow+broad fits to the two emission-line complexes, with the corresponding parameters summarized in 
Table~\ref{tab:ha_oiii_broad}. The narrow+broad models are favored by $\Delta\mathrm{BIC}=288.9$ for the 
[O\,\textsc{iii}] doublet and $13.7$ for the 
H$\alpha$+[N\,\textsc{ii}] complex, with broad-component flux significances of $9.46$ for 
[O\,\textsc{iii}]\,$\lambda5008$ and $4.88$ for H$\alpha$. The higher S/N and relative isolation of [O\,\textsc{iii}]\,$\lambda5008$ make its broad wings more readily identifiable. In contrast, the overlap of broad H$\alpha$ emission with the neighboring [N\,\textsc{ii}] lines makes the decomposition less well constrained, with comparatively more free parameters in the H$\alpha$+[N\,\textsc{ii}] model that incurs a larger 
BIC penalty. This complex model gives a broad 
[N\,\textsc{ii}]\,$\lambda6585$ component with 
$\mathrm{S/N}=2.46$, while \citet{MarquesChaves2026} 
detected broad [N\,\textsc{ii}] emission in their NIRSpec G395M fixed-slit spectrum of the same galaxy at higher significance 
($\mathrm{S/N}\simeq6.5$). 

Although fitted independently, the broad [O\,\textsc{iii}] and H$\alpha$ components 
have consistent intrinsic velocity dispersions of $228.6\pm14.4$ and $216.0\pm15.6$~km~s$^{-1}$, respectively, corresponding to FWHM values of 
$538\pm34$ and $509\pm37$~km~s$^{-1}$. Their narrow components also have consistent intrinsic dispersions of $98.3\pm2.5$ and $98.6\pm5.0$~km~s$^{-1}$. The broad components contribute approximately $30\%$ and $36\%$ of the respective line fluxes, with centroid offsets of $+15\pm7$ and 
$+34\pm26$~km~s$^{-1}$ relative to their narrow components. The agreement between the recovered kinematics is not imposed by the fitting procedure, as the two emission-line complexes were fitted separately. An additional kinematic analysis of H$\beta$ is 
presented in Appendix~\ref{app:hbeta_joint}.

\begin{table}[!t]
    \centering
    \caption{Parameters of the narrow- and broad-component fits to 
    [\ion{O}{3}]~$\lambda5008$ and H$\alpha$ in the innermost radial bin. The $\Delta{\rm BIC}$ values compare the narrow-only and 
    narrow+broad models for the [\ion{O}{3}] doublet and the 
    H$\alpha$+[\ion{N}{2}] complex, respectively. All velocity dispersions, FWHM values, and centroid offsets are in km~s$^{-1}$. Dispersions and FWHM values are corrected for 
    instrumental broadening.}
    \label{tab:ha_oiii_broad}

     \begingroup
    \small
    \renewcommand{\arraystretch}{0.92}
    \setlength{\tabcolsep}{3pt}

    \begin{tabular*}{\columnwidth}
    {@{\extracolsep{\fill}}lcc@{}}
        \hline
        Profile features &
        [\ion{O}{3}]~$\lambda5008$ &
        H$\alpha$ \\
        \hline

        Radial range
        & \multicolumn{2}{c}{$r<0.1653^{\prime\prime}$} \\

        Broad-component S/N
        & 9.46
        & 4.88 \\

        $\Delta{\rm BIC}$
        & 288.9
        & 13.7 \\

        Broad flux fraction
        & $0.303\pm0.033$
        & $0.360\pm0.070$ \\

        Intrinsic narrow dispersion
        & $98.3\pm2.5$
        & $98.6\pm5.0$ \\

        Intrinsic broad dispersion
        & $228.6\pm14.4$
        & $216.0\pm15.6$ \\

        Intrinsic broad FWHM
        & $538\pm34$
        & $509\pm37$ \\

        Broad centroid offset
        & $+15\pm7$
        & $+34\pm26$ \\

        \hline
    \end{tabular*}
    \endgroup
\end{table}

\begin{figure}[!t]
    \centering
    \includegraphics[width=\columnwidth]
    {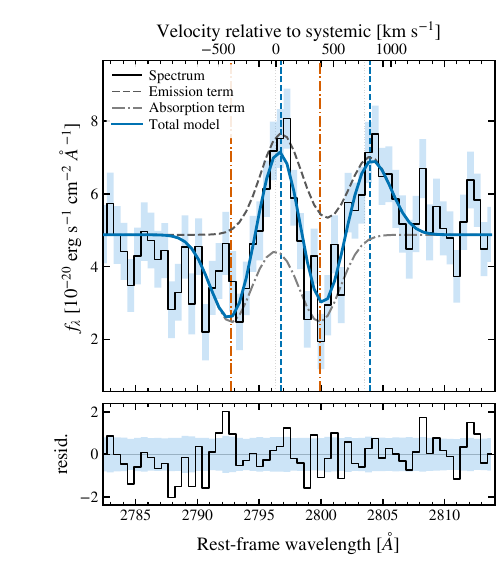}
    \caption{Mg\,\textsc{ii}~$\lambda\lambda2796,2803$ in the central stacked G235H spectrum ($r<0.1653^{\prime\prime}$). The black curve shows the data, the light-blue shading denotes the $1\sigma$ spectral uncertainty, and the solid blue curve shows the simultaneous continuum-plus-emission-plus-absorption fit. The dashed and dash-dotted curves show the summed emission and absorption contributions, respectively. The lower panel shows the data--model residuals. The upper velocity axis is referenced to Mg\,\textsc{ii}~$\lambda2796$ at the local nebular redshift measured from [\ion{O}{3}]~$\lambda5008$. Gray dotted lines mark the doublet wavelengths at this reference redshift, while blue dashed and orange dash-dotted lines indicate the fitted emission and absorption centroids.}
    \label{fig:MgII_Central_Bin}
\end{figure}

The same central radial bin also shows a 
Mg\,\textsc{ii} P-Cygni profile, with both emission and absorption detected at $\mathrm{S/N}>6$ (Figure~\ref{fig:MgII_Central_Bin}). The results are summarized in Table~\ref{tab:mgii_central_bin}. Relative to the systemic velocity defined by 
[O\,\textsc{iii}]\,$\lambda5008$, the fitted velocity offsets are
\begin{equation}
\Delta v_{\rm abs}=-389\pm60~\mathrm{km~s^{-1}},
\qquad
\Delta v_{\rm em}=+47\pm38~\mathrm{km~s^{-1}},
\end{equation} 

revealing near-systemic emission and strongly 
blueshifted absorption. The latter directly traces Mg$^+$-bearing gas moving toward the observer relative to the systemic velocity. 

Together, the broad nebular emission and blueshifted Mg\,\textsc{ii} absorption provide strong observational evidence for a metal-bearing outflow in the central kpc of J0217-0208, and we discuss the implications of these results for the observed positive metallicity gradient in Section~\ref{sec:outflows_discussion}.

\begin{table}[!t]
    \centering
    \caption{Mg\,\textsc{ii} emission and absorption measurements in the innermost radial bin. Fluxes are summed over the doublet and are reported in units of $10^{-20}$ erg s$^{-1}$ cm$^{-2}$. The absorption flux is the positive magnitude of the fitted continuum deficit. Velocity offsets are in km s$^{-1}$.}
    \label{tab:mgii_central_bin}

    \begingroup
    \small
    \renewcommand{\arraystretch}{0.92}

    \begin{tabular*}{\columnwidth}
    {@{\extracolsep{\fill}}lc@{}}
        \hline
        Mg\,\textsc{ii} feature & Value \\
        \hline

        Radial range
        & $r<0.1653^{\prime\prime}$ \\

        Emission flux
        & $147.5\pm21.8$ \\

        Absorption flux
        & $143.9\pm20.7$ \\

        Emission S/N
        & $6.77$ \\

        Absorption S/N
        & $6.96$ \\

        $\Delta v_{\rm em}$
        & $+47\pm38$ \\

        $\Delta v_{\rm abs}$
        & $-389\pm60$ \\

        \hline
    \end{tabular*}
    \endgroup
\end{table}

\section{Discussion}
\label{sec:discussion}

\subsection{Comparison to literature metallicity gradients and simulations}
\label{sec:gradient_comparison}

\begin{figure*}[t]
    \centering
    \includegraphics[width=\textwidth]
    {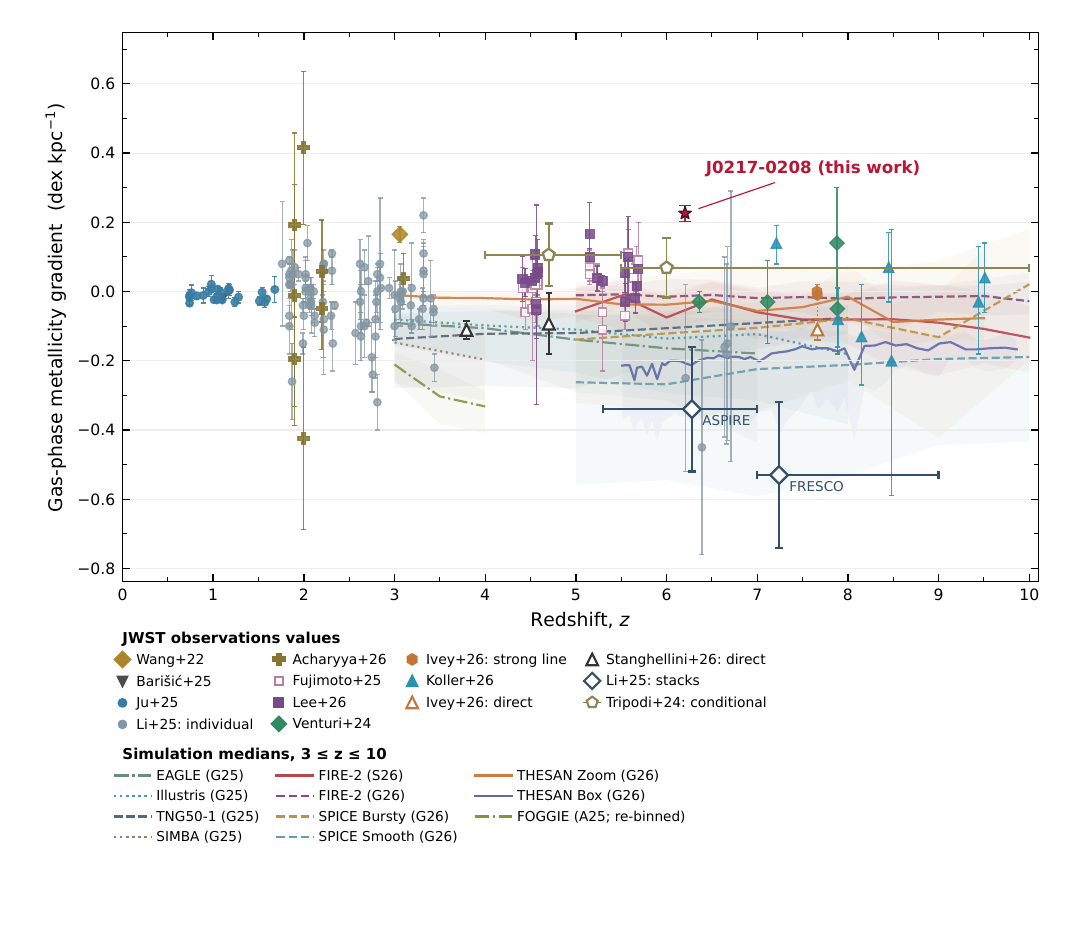}
    \caption{ Radial gas-phase metallicity gradients as a function
    of redshift. The red star marks the adopted strong-line
    gradient of J0217. Literature observation measurements are taken from
\citet{Wang2022}, \citet{Barisic2025}, \citet{Ju2025},
\citet{Li2025}, \citet{Fujimoto2025},
\citet{Lee2026}, \citet{Venturi2024},
\citet{Ivey2026}, \citet{Koller2026},
\citet{Stanghellini2026}, \citet{Tripodi2024},
and \citet{Acharyya2026}. Open triangles distinguish direct-$T_{\rm e}$
    estimates, the dotted connector joins the two  diagnostics for ID6355 in \citet{Ivey2026}. Open diamonds represent the ASPIRE and FRESCO stacks of \citet{Li2025}, open pentagons show the two disjoint JADES stacks of \citet{Tripodi2024}, whose abundance interpretation assumes that changes in the blended spectral feature are dominated by [Ne\,{\sc iii}]. Horizontal bars on stacks show their contributing redshift ranges. Vertical bars are the reported gradient uncertainties. 
    In the simulation legend, G25 refer to
    \citet{Garcia2025},
    A25 to \citet{Acharyya2025FOGGIE}.
    }

        \label{fig:gradient_redshift}
\end{figure*}

Beyond its exceptional global properties described in Section~1, the radial oxygen abundance profile of J0217 differs substantially from those of most galaxies at comparable redshifts. Figure~\ref{fig:gradient_redshift} compares the gas-phase metallicity gradient of this galaxy with the literature measurements from JWST observations and predictions from cosmological hydrodynamical simulations. The gradient derived from the stacked radial-bin spectra, $\nabla Z=+0.226\pm0.023$~dex~kpc$^{-1}$, places J0217 among the galaxies with the steepest positive metallicity gradients reported at high redshift. The outward increase in metallicity extends to $2.84$~kpc and is consistently recovered from the individual spaxel measurements and across all four azimuthal quadrants. Although the magnitude of the gradient depends on the adopted strong-line calibration, the four alternative calibrations also yield positive slopes of $\ge+0.11$~dex~kpc$^{-1}$ at $\ge6\sigma$ significance (Appendix~\ref{app:alternative_calibrations}). The inverted abundance profile is therefore not driven by a particular region of the galaxy or by the choice of strong-line calibration. 

Galaxies near cosmic noon at $z\sim1$--$4$ exhibit nearly flat metallicity gradients on average, although with considerable scatter among individual galaxies \citep{Wang2022,Ju2025,Li2025,Acharyya2026}. One notable exception is the gravitationally lensed galaxy GLASS-Zgrad1 at $z=3.06$, with a positive gradient of $+0.165\pm0.023$~dex~kpc$^{-1}$, for which tidal interaction with a nearby massive galaxy was proposed as a possible origin \citep{Wang2022}. At higher redshifts, the ALPINE--CRISTAL--JWST studies of massive star-forming galaxies at $4<z<6$ generally find flat or mildly positive metallicity gradients \citep{Fujimoto2025,Lee2026}. In particular, \citet{Lee2026} report median gradients of $+0.038\pm0.013$ and $+0.051\pm0.026$~dex~kpc$^{-1}$ for disk and non-disk galaxies, respectively, with no significant difference between the two populations. Even the shallower gradients obtained for J0217 using alternative calibrations exceed these median values, highlighting the unusual chemical structure of J0217 relative to massive star-forming galaxies at comparable epochs. 

During the epoch of reionization, spatially resolved measurements reveal a diversity of abundance profiles, although most individual gradients are consistent with zero within their uncertainties \citep{Venturi2024,Ivey2026,Koller2026}. Efficient redistribution of metals through stellar feedback and galaxy interactions has been proposed to explain the flat gradients observed in several systems \citep{Venturi2024,Ivey2026}. A particularly relevant comparison to J0217 is the starburst galaxy SXDF-NB1006-2 at $z=7.21$, for which \citet{Koller2026} measure a positive metallicity gradient of $+0.14^{+0.05}_{-0.06}$~dex~kpc$^{-1}$. Ionized outflows have also been identified in this galaxy through broad [O\,{\sc iii}]$\lambda5008$ emission \citep{RenRIOJA2025}. \citet{Koller2026} suggest that the inverted gradient may result from a combination of central dilution by metal-poor gas accretion and the removal of newly produced metals through outflows. The coexistence of a positive metallicity gradient and outflow activity in J0217 provides another example of this phenomenon, but in a substantially more massive galaxy with $\log(M_*/M_\odot)=10.2^{+0.1}_{-0.2}$ \citep{Harikane2025}. 

Population-averaged values at similar redshifts present a different picture. From stacked spectra of galaxies in ASPIRE and FRESCO, \citet{Li2025} report negative gradients of $-0.34\pm0.18$ and $-0.53\pm0.21$~dex~kpc$^{-1}$ over $5.3<z<7.0$ and $7.0<z<9.0$, respectively, whereas the JADES stacked values of \citet{Tripodi2024} at $z\sim6$ are consistent with a flat gradient. These measurements characterize ensemble-averaged abundance profiles and do not capture the diversity of gradients among individual galaxies. 

Cosmological simulations provide further insight into the origin and diversity of these abundance profiles. \citet{Garcia2025} find predominantly negative median metallicity gradients in EAGLE, Illustris, TNG50, and SIMBA. Similarly, \citet{Ibrahim2025} recover negative gas-phase metallicities up to $z=5$, regardless of the adopted supernova feedback model. To figure out the impact of stellar feedback on metallicity gradients, \citet{Garcia2026} show that the bursty-feedback models FIRE-2 \citep{Hopkins2018}, SPICE Bursty \citep{Bhagwat2024}, and THESAN Zoom \citep{Kannan2025} produce systematically flatter metallicity gradients than the smoother-feedback models SPICE Smooth and THESAN Box \citep{Kannan2022,Garaldi2022,Smith2022}. However, strongly positive gradients remain rare even in simulations with bursty stellar feedback. Only approximately $1.4\%$ of galaxies in the combined simulation sample of \citet{Garcia2026} exhibit gradients greater than $+0.1$~dex~kpc$^{-1}$, with such gradients being particularly rare at higher stellar masses. All five strong-line calibrations applied to J0217 yield best-fitting gradients above this threshold, placing its abundance profile among those that remain difficult to reproduce in current simulations.

The reionization-era FIRE-2 simulations of \citet{Sun2026} predict a median metallicity gradient of approximately $-0.1$~dex~kpc$^{-1}$ at $z\sim6$, but individual simulated galaxies can exhibit positive gradients reaching approximately $+0.2$~dex~kpc$^{-1}$. These simulations, together with the FOGGIE results \citep{Acharyya2025FOGGIE}, demonstrate that instantaneous metallicity gradients can differ substantially from their longer-term behaviour. While such variations provide a possible explanation for the inverted abundance profile of J0217, its high stellar mass, coherent velocity field consistent with ordered rotation, and evidence for vigorous central outflow activity make it a particularly valuable system for investigating the physical processes responsible for positive metallicity gradients. Reproducing this combination of properties provides a more stringent test of feedback and metal redistribution in simulations than reproducing the metallicity gradient steepness alone. The rarity of such strongly positive gradients among the observed galaxy population may therefore reflect both the uncommon physical conditions required to establish them and the relatively short duration of the inverted abundance phase.
 We examine the nature of the central outflow and its connection to the inverted abundance profile in the following sections.

\subsection{Metal-bearing central outflows}
\label{sec:outflows_discussion}

Broad H$\alpha$ and [\ion{O}{3}] emission in J0217-0208 was previously reported by \citet{Harikane2025} from its integrated NIRSpec spectrum. Our spatially resolved analysis of the same IFU data establishes the presence of significant broad emission in both [\ion{O}{3}] and H$\alpha$ within the central kpc, coinciding with the region of lowest inferred oxygen abundance. The independently fitted broad components have consistent intrinsic FWHM values of $538\pm34$ and $509\pm37$~km~s$^{-1}$, respectively, and contribute approximately 30--36\% of their total line fluxes. An independent analysis of JWST/NIRSpec G395M fixed-slit spectroscopy by \citet{MarquesChaves2026} identified broad components in H$\alpha$, [\ion{O}{3}], [\ion{N}{2}], and H$\beta$, with a common FWHM of $595\pm124$~km~s$^{-1}$, consistent with our measurements.

From the broad H$\alpha$ flux and the broad H$\beta$ flux constrained through simultaneous fitting of H$\beta$ and [\ion{O}{3}] (Appendix~\ref{app:hbeta_joint}), we obtain a broad-component Balmer decrement of $(\mathrm{H}\alpha/\mathrm{H}\beta)_{\rm broad}=3.58\pm0.99$. Although the measured ratio exceeds the intrinsic Case-B recombination value of 2.86, the excess is not statistically significant. Using fixed-slit spectroscopy, \citet{MarquesChaves2026} found substantially higher dust attenuation in the broad component, with $E(B-V)_{\rm broad}=0.57\pm0.26$, compared to $E(B-V)_{\rm narrow}=0.06\pm0.05$. Despite the differences between our central IFU aperture and their slit-loss-corrected fixed-slit extraction, our measurement is consistent with their inference of a dusty outflow. Given the uncertainty in our Balmer decrement and the conditional nature of the broad H$\beta$ detection, our measurements provide supporting evidence for dust attenuation in the outflowing gas.

The intrinsic velocity dispersions of the broad components in J0217 ($\sigma_{\rm broad}\simeq216$--$229$~km~s$^{-1}$) fall within the range of 130--340~km~s$^{-1}$ measured for ionized outflows in massive and luminous star-forming galaxies at $z\sim3$--$9$ by \citet{RodriguezDelPino2026}. Similar broad [\ion{O}{3}] emission, with an intrinsic FWHM of $629\pm162$~km~s$^{-1}$, has been associated with an ionized outflow in the starburst galaxy SXDF-NB1006-2 at $z=7.21$ \citep{RenRIOJA2025}, which also exhibits a positive metallicity gradient \citep{Koller2026}. Although broad nebular emission associated with outflows is often blueshifted, approximately symmetric broad H$\alpha$ and [\ion{O}{3}] profiles have been observed in the outflow of GS5001 at $z=3.47$ \citep{Lamperti2024}. The small centroid offsets of the broad components in J0217 are therefore consistent with an outflow interpretation. Furthermore, the consistent widths of the broad permitted and forbidden transitions disfavor an origin in a dense AGN broad-line region, where [\ion{O}{3}] emission would be collisionally suppressed.

The \ion{Mg}{2} P-Cygni profile provides complementary evidence for outflowing gas in J0217. Blueshifted absorption accompanied by near-systemic or redshifted emission is a characteristic signature of resonant scattering in an expanding medium \citep{Prochaska2011,Rubin2011,Martin2013}. The absorption centroid of $-389\pm60$~km~s$^{-1}$ directly traces Mg$^{+}$-bearing gas moving toward the observer along the line of sight to the central continuum source. While low-ionization absorption has been extensively used to investigate outflows in star-forming galaxies at $z\sim2$--$4$ \citep{Kehoe2025,Kehoe2026}, recent JWST observations have extended these measurements into the epoch of reionization \citep{Lyu2026,VasanGC2026,Zhu2026}. The magnitude of the absorption velocity offset in J0217 is comparable to the characteristic outflow velocities of $\sim300$--$400$~km~s$^{-1}$ inferred from stacked \ion{Mg}{2} spectra at high redshift by \citet{Lyu2026}, although the measurement methods differ. The detection of these complementary outflow signatures in an individual galaxy at $z=6.2$ allows us to connect the motions of metal-bearing gas directly to its spatially resolved chemical abundance structure.

The extreme nature of the compact starburst in J0217 provides a natural explanation for its strong central outflow. Its high star formation rate surface density, $\Sigma_{\rm SFR}\simeq316~M_\odot~{\rm yr}^{-1}~{\rm kpc}^{-2}$, and young stellar population favor efficient stellar feedback \citep{MarquesChaves2026}. In particular, \citet{MarquesChaves2026} discuss radiation pressure as a possible driver of the dusty outflow in J0217, given its compactness and intense star formation. Stellar winds and supernova feedback may also contribute to driving the observed gas motions. The observed outflow kinematics are consistent with those of stellar-feedback-driven winds, and the absence of compelling evidence for AGN ionization (Section~\ref{sec:ionization_discussion}) further favors a stellar origin.

\citet{RodriguezDelPino2026} find that outflowing gas in massive high-redshift star-forming galaxies is, on average, more dust attenuated and $\simeq0.13$~dex more metal-enriched than the ambient ISM, suggesting that stellar-driven outflows play an important role in redistributing both metals and dust. In J0217, the combination of broad [\ion{O}{3}] and H$\alpha$ emission and strongly blueshifted \ion{Mg}{2} absorption establishes the presence of a central outflow. Together with the enhanced dust attenuation of the broad component reported by \citet{MarquesChaves2026}, these observations support the transport of metals and dust out of the central regions of the galaxy. Although we do not directly constrain the oxygen abundance of the outflowing gas, the spatial coincidence of the outflow signatures with the central abundance depression favors feedback-driven metal removal as a mechanism contributing to the inverted metallicity profile of J0217, as discussed in Section~5.4.

\subsection{Ionization conditions}
\label{sec:ionization_discussion}

Identifying the dominant ionization mechanism in J0217 is particularly important for interpreting its inverted metallicity profile. If AGN photoionization contributes substantially to the nebular emission in the central regions, the strong-line calibrations derived for star-forming galaxies may yield systematically biased oxygen abundances. For example, \citet{Ivey2026} discuss the possibility that AGN ionization artificially flattens the strong-line metallicity gradient of ID6355 at $z\simeq7.66$, for which they obtain a negative gradient using the direct-$T_{\rm e}$ method. Our spatially resolved excitation diagnostics allow us to investigate whether AGN-like excitation is preferentially associated with the central abundance depression in J0217.

In the [\ion{N}{2}]-BPT diagram (Figure~\ref{fig:j0217_bpt}), the five stacked radial-bin measurements lie above the empirical boundary of \citet{Kauffmann2003}, with several also lying above the ``maximum starburst'' boundary of \citet{Kewley2001}. However, these local demarcations do not reliably distinguish AGN from star-forming galaxies at high redshift, where harder stellar ionizing spectra and different nebular conditions shift the star-forming locus toward regions traditionally associated with AGN \citep{Steidel2016,Sanders2023Excitation,Cameron2023JADES,Shapley2025AURORA,Clarke2026}. Of particular interest is the offset of J0217 toward higher
[\ion{N}{2}]/H$\alpha$ ratios relative to the high-redshift stacked values of \citet{Clarke2026}(Figure~\ref{fig:j0217_bpt}). The super-solar nitrogen-to-oxygen abundance ratio reported for J0217 by \citet{MarquesChaves2026},
$\log(\mathrm{N/O})\simeq-0.30$, provides a natural explanation for its elevated [\ion{N}{2}]/H$\alpha$ ratios. Recent models by \citet{Scharre2026} demonstrate that the extreme rest-optical emission-line ratios of high-redshift galaxies can be reproduced through a combination of harder stellar ionizing spectra, elevated ionization parameters, and enhanced nitrogen abundances. The position of J0217 in the BPT diagram is therefore consistent with its extreme starburst properties and nitrogen enhancement, without requiring an AGN contribution.

The compactness, exceptional UV luminosity, and nitrogen enhancement of J0217 resemble the properties of GN-z11 and other UV-luminous galaxies at high redshift, for which recent studies suggest that very massive stars may contribute significantly to their UV luminosities, chemical enrichment, and stellar feedback \citep{Chen2026,Yang2026}. We investigate the spatially resolved nitrogen abundance of J0217 and its connection to this emerging population of galaxies in a forthcoming study.

None of the strong-line ratios adopted in our oxygen-abundance analysis contains a nitrogen emission line. The auroral-line diagnostics of \citet{Mazzolari2024Diagnostics} provide a complementary test of the ionizing source that does not rely on nitrogen emission. These diagnostics exploit the more efficient heating of the gas by harder AGN ionizing spectra, which can enhance the temperature-sensitive [\ion{O}{3}]~$\lambda4364$ emission relative to H$\gamma$. Both innermost stacked radial-bin measurements and the majority of individual spaxels lie below the AGN-only demarcations in all three diagnostic diagrams (Figure~\ref{fig:Mazzolari_AGN}). A small number of spaxels lie nominally above the boundaries in panels (a) and (b), but their $1\sigma$ uncertainties extend across the demarcations. Consequently, we do not identify any central region whose excitation requires AGN photoionization according to these diagnostics. Although the higher ionization-sensitive line ratios in the innermost bin are consistent with more highly excited gas, the measurements do not indicate a change in the dominant ionization mechanism between the two central bins. 

Our spatially resolved results are further supported by the independent NIRSpec fixed-slit observations of \citet{MarquesChaves2026}. While they also find an ambiguous classification of J0217 in the [\ion{N}{2}]-BPT diagram, the low [\ion{S}{2}]/H$\alpha$ ratio, upper limit on [\ion{O}{1}]/H$\alpha$, and non-detection of nebular He~\textsc{ii}~$\lambda4686$ are consistent with stellar photoionization. Their additional nitrogen-independent diagnostics support the interpretation that the elevated [\ion{N}{2}]/H$\alpha$ ratios reflect the unusual physical and chemical conditions of the starburst rather than AGN-dominated excitation. Our IFU measurements extend this result by showing that there is no compelling evidence for a spatially localized AGN-dominated region within the central kpc. In addition, the consistent kinematics of the broad H$\alpha$ and forbidden [\ion{O}{3}] emission, together with the blueshifted Mg~\textsc{ii} absorption, favor an outflow interpretation over an origin of the broad Balmer emission in an AGN broad-line region, as discussed in Section~\ref{sec:outflows_discussion}.

Taken together, the spatially resolved excitation diagnostics, the independent spectroscopic constraints of \citet{MarquesChaves2026}, and the extreme starburst properties of J0217 favor stellar photoionization as the dominant source of its observed nebular emission. Although an AGN contribution cannot be excluded given the limitations of rest-optical diagnostics at high redshift \citep{Scholtz2025JADES,Juodzbalis2026JADES}, our observations provide no evidence that AGN photoionization is responsible for the inferred central abundance depression. The agreement between the strong-line and direct-$T_{\rm e}$ oxygen abundances in the two innermost radial bins further supports the adopted central abundance estimates. We therefore favor a physical interpretation of the inverted metallicity profile associated with the intense star formation and central outflow activity in J0217, rather than attributing it to AGN contamination of the metallicity-sensitive line ratios. Since our excitation diagnostics use the total emission-line fluxes, we cannot independently constrain the ionization mechanism of the outflowing gas.

\subsection{The origin of the positive metallicity gradient}

\begin{figure*}[t]
    \centering
    \includegraphics[width=\textwidth]{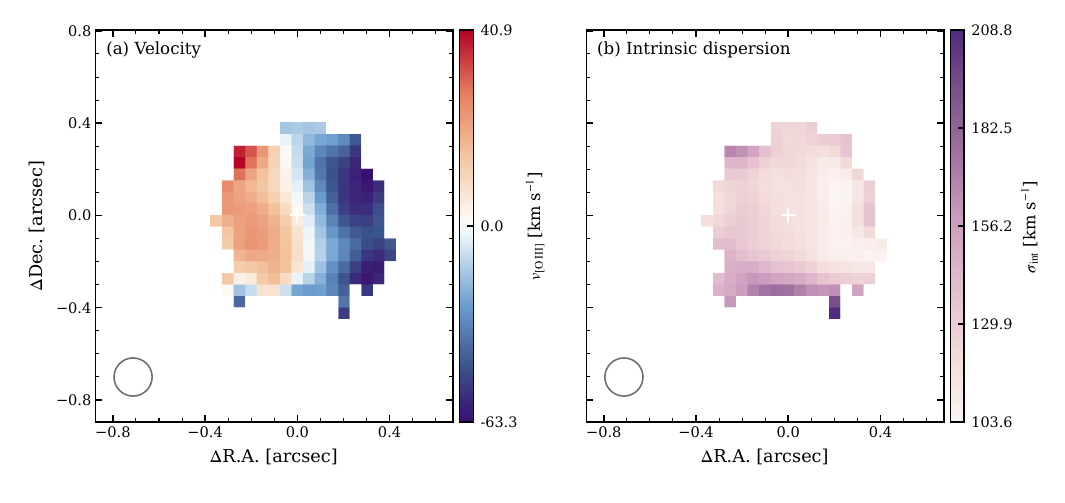}
    \caption{Spatially resolved [O III] $\lambda5008$ kinematics of J0217-0208, restricted to the spaxels used in the strong-line metallicity analysis. Panel (a) shows the line-of-sight velocity relative to the best-fitting [O III] redshift of the innermost stacked radial bin, while panel (b) shows the intrinsic velocity dispersion corrected for instrumental broadening. The white crosses mark the adopted galaxy center, and the gray circles indicate the PSF FWHM.}
    \label{fig:rotation}
\end{figure*}

The coexistence of a steep positive metallicity gradient, vigorous central outflow activity, and ordered large-scale gas motions makes J0217-0208 a particularly remarkable system at $z\simeq6.2$. Given the intense star formation in its central regions, where rapid chemical enrichment would normally be expected, the relatively low central oxygen abundance suggests that the retention of newly synthesized metals is inefficient. The spatial coincidence of the central abundance depression and the outflow signatures discussed in Section~\ref{sec:outflows_discussion} favors a scenario in which stellar feedback preferentially removes enriched material from the central starburst, potentially followed by redistribution and reaccretion at larger galactocentric radii. In particular, \citet{Sun2025} demonstrate that positive metallicity gradients can develop following major episodes of star formation through the ejection of enriched material by stellar feedback. This scenario is particularly relevant to J0217 given its extreme starburst properties and the direct observational evidence for central outflows.

Preferential ejection of newly synthesized metals before they mix with the ambient ISM would reduce the effective metal yield retained in the central regions, suppressing the chemical enrichment otherwise expected from the intense central star formation. Reaccretion of previously ejected material at larger galactocentric radii could further enhance the metallicity in the outskirts, contributing to the steep positive gradient \citep{Wang2019,Venturi2024,Sharda2021}. Chemical evolution models have demonstrated that the combination of preferential central metal loss and reaccretion of enriched material can produce transient positive gas-phase metallicity gradients during the early stages of inside-out disk formation \citep{Schonrich2017}.
Additional support for the redistribution of chemically processed material in J0217 comes from the extended dust reservoir detected with ALMA, with an effective radius of $1.37\pm0.44$~kpc, approximately five times larger than that of the compact rest-UV stellar component \citep{MarquesChaves2026}, interpreted alongside the higher dust attenuation of the broad nebular component as evidence for the transport of dust beyond the central starburst. Our spatially resolved abundance measurements suggest that this feedback activity may also influence the distribution of gas-phase metals on kiloparsec scales. Given the relatively high stellar mass of J0217, recycling of previously ejected material through galactic fountains provides a physically motivated mechanism for redistributing metals within the galaxy rather than permanently removing them from its halo \citep{Oppenheimer2010,Muratov2017,Nelson2019,RodriguezDelPino2026}.

An important constraint on this interpretation is the overall azimuthal coherence of the inverted abundance profile (Figure~\ref{fig:quadrant_metallicity}). The positive gradients recovered across all four quadrants indicate that the abundance structure is not dominated by a single localized region. This does not necessarily require an isotropic outflow, since preferential metal removal from a common central gas reservoir can suppress central enrichment relative to the outskirts in all radial directions. If the higher abundances at larger radii also result from the recycling of enriched material, the azimuthal coherence of the gradient requires the chemical effects of such redistribution to extend over a broad range of azimuthal angles at the spatial resolution of our observations. The localized metallicity variations in Q2 and Q3 could reflect the directional nature of outflows or localized accretion of metal-poor gas, although our current data do not allow us to distinguish between these possibilities. The observed abundance structure is therefore consistent with centrally concentrated metal loss, potentially accompanied by widespread redistribution of enriched gas.

Equally remarkable is the coherent ionized-gas velocity field of J0217, which provides evidence for ordered disk rotation based on [O\,\textsc{iii}]\,$\lambda5008$ (Figure~\ref{fig:rotation}; consistent results are obtained from H$\alpha$), in agreement with previous ALMA observations of [\ion{C}{2}]~158~$\mu$m \citep{Harikane2020}. Differential rotation and mixing within the disk may contribute to smoothing azimuthal metallicity variations on relatively 
short timescales. However, the nearly face-on orientation of J0217 makes the intrinsic rotational velocity uncertain owing to the large inclination correction required. We therefore cannot robustly constrain the timescale over which azimuthal metallicity variations may be smoothed. The presence of such ordered gas motions alongside central feedback within the first billion years of cosmic history is particularly noteworthy. Cosmological simulations suggest that strong stellar feedback can substantially disturb gas kinematics and that positive metallicity gradients preferentially occur in galaxies with weaker rotational support \citep{Ma2017,Sun2025}. However, galactic fountains can redistribute enriched material toward larger disk radii while contributing to the angular momentum growth of the disk \citep{Grand2019}. Although the latter simulations primarily demonstrate the flattening of metallicity gradients, they illustrate how metal redistribution can coexist with disk growth. J0217 thus provides an important observational constraint on how efficiently stellar feedback can modify the chemical structure of an early massive galaxy without substantially disturbing its ordered large-scale gas motions. Detailed dynamical modeling of the disk kinematics and constraints on the dynamical mass using the NIRSpec IFU observations from this program will be presented in a 
forthcoming study (Gupta et al., in prep.).

Central dilution by the accretion of relatively metal-poor gas provides an alternative mechanism for producing an inverted abundance profile \citep{Cresci2010,Dekel2009}. Early chemical evolution models of inside-out disk formation also predict initially flat or inverted metallicity gradients because of inefficient central chemical enrichment in the presence of substantial primordial gas infall \citep{Chiappini2001}.
 Tidal interactions could also contribute to central gas inflows \citep{Kewley2006,Torrey2012,Wang2022}, particularly given the faint companion identified at a projected separation of $\simeq2$~kpc from J0217 \citep{MarquesChaves2026}. However, its relatively regular morphology, ordered velocity field, and azimuthally coherent abundance profile provide no compelling evidence for a strongly disruptive accretion or interaction event. While smooth gas accretion could contribute to central dilution or fuel the central starburst, we do not directly identify such an inflow. In contrast, the metal-bearing outflow detected in the central regions provides direct observational motivation for favoring feedback-driven metal removal. 

The extreme compactness and intensity of the central starburst in J0217 may explain why stellar feedback is particularly efficient in this system. Its unusual nitrogen enhancement and inverted oxygen-abundance profile may reflect complementary aspects of an intense episode of stellar enrichment and feedback, potentially involving very massive stars as discussed in Section~\ref{sec:ionization_discussion}. Once efficient metal removal subsides, continued central chemical enrichment and mixing within the ISM would act to weaken the inverted abundance profile. The rarity of similarly steep positive gradients at comparable redshifts (Figure~\ref{fig:gradient_redshift}), together with the rapid evolution of metallicity gradients predicted by simulations \citep{Ma2017,Sun2025,Sun2026}, is consistent with such profiles having a short visibility window. We thus favor a scenario in which J0217 is observed during a rare evolutionary phase in which intense stellar feedback suppresses central chemical enrichment and redistributes metals while ordered large-scale gas motions are maintained, establishing its observed steep positive metallicity gradient. The coexistence of these properties provides an important observational constraint on the interplay between stellar feedback, chemical enrichment, and early disk assembly during the epoch of reionization.

\subsection{Systematic effects on the abundance profile and direct electron temperature comparison}
\label{sec:metallicity_systematics}

The positive metallicity gradient in J0217 is consistently recovered from the spaxel-based and stacked radial-bin measurements, across all four azimuthal quadrants, and using different strong-line calibrations. Although the magnitude of the gradient is calibration dependent (Appendix~\ref{app:alternative_calibrations}), its positive sign is robust to the choice among the calibrations tested. Our adopted calibrations of \citet{Sanders2026} are particularly appropriate for this analysis because they are anchored to direct electron-temperature measurements of high-redshift galaxies.

The four strong-line ratios used in our analysis are not independent, as O32 and R23 are combinations of O3 and O2. Furthermore, these ratios are sensitive to the ionization parameter and ionizing spectrum in addition to metallicity. The overall increase in N2 and decrease in O3N2 with radius (Figure~\ref{fig:additional_ratios}) are also consistent with increasing metallicity, although both ratios depend on N/O \citep{Scholte2025,Sanders2026}. Similarly, the radial decrease in Ne3O2 and O32 is consistent with decreasing ionization parameter toward the outskirts, as expected from the observed anti-correlation between ionization parameter and metallicity 
\citep{perezmontero2014,sanders2020}. Although we cannot fully disentangle the effects of metallicity and ionization conditions, the observed trends in these additional ratios support our interpretation of a positive 
metallicity gradient.

The direct-$T_{\rm e}$ oxygen abundances in the two innermost radial bins are consistent with the strong-line estimates, with a median difference of only $-0.079$~dex ($Z_{\rm strong}-Z_{\rm direct}$) among the common matched spaxels (Appendix~\ref{app:metallicity_comparison}). The observed offset is smaller than the intrinsic scatter of $0.1$--$0.2$~dex in oxygen abundance 
associated with strong-line calibrations \citep{Sanders2026}, and therefore does not indicate a substantial additional 
systematic uncertainty in the central metallicities. This agreement supports the adopted central abundance estimates, although the limited radial coverage of the auroral-line detections prevents an independent determination of the full gradient. Systematic uncertainties in the direct-method abundances remain associated with the adopted temperature--temperature relation and electron density \citep{Cataldi2025,Sanders2026}. In particular, the higher integrated abundance inferred by \citet{Harikane2025} when accounting for multiple density and temperature components highlights the importance of unresolved gas structure for the absolute abundance scale. A spatially uniform abundance offset, however, would not alter the measured gradient.

Our measurements are also subject to finite spatial resolution and spatial covariance between adjacent radial bins. While PSF homogenization minimizes artificial line-ratio variations arising from wavelength-dependent spatial resolution, beam smearing can still affect the measured gradient \citep{Lee2026}. Empirical uncertainty rescaling accounts for additional spectral noise but does not explicitly propagate covariance between radial bins. These effects should therefore be considered when interpreting the formal significance and magnitude of the gradient. Nevertheless, the collective results establish a coherent outward increase in the strong-line oxygen abundance at the spatial resolution of our observations. The principal remaining uncertainties concern the intrinsic steepness of the gradient, the absolute abundance scale, and the quantitative contribution of feedback-driven metal redistribution.

\section{Conclusions and Summary}
\label{sec:summary}

We have used JWST/NIRSpec IFU observations with G235H and G395H to investigate the spatial distribution of gas-phase oxygen abundance, excitation, and gas motions in J0217 at $z_{\rm sys}=6.204$. The data were matched to a common PSF, and the analysis used individual spaxels and five circular radial bins centred on the [O\,\textsc{iii}]\,$\lambda5008$ emission. Our main findings are as follows:

\begin{enumerate}
\item We find a steep positive metallicity gradient of $+0.226\pm0.023$~dex~kpc$^{-1}$ from the stacked radial-bin spectra extending to 2.84~kpc, and $+0.252\pm0.011$~dex~kpc$^{-1}$ from the mean spaxel metallicities. Positive gradients are recovered in all four azimuthal quadrants and with four alternative strong-line calibrations. J0217 thus exhibits one of the steepest positive metallicity gradients reported at high redshifts.

\item The detection of [\ion{O}{3}]~$\lambda4364$ enables direct-$T_{\rm e}$ metallicity measurements within the central 1.42~kpc. These values agree with the strong-line estimates within their uncertainties, with a median offset of only $-0.079$~dex among the common matched spaxels. The limited radial coverage of the auroral-line detections, however, prevents an independent determination of the full gradient.

\item The spatially resolved BPT and auroral-line excitation diagnostics favor star formation as the dominant ionizing source in J0217. We find no compelling evidence that AGN ionization is responsible for the observed difference in strong-line ratios in the central regions relative to the outskirts.

\item Broad [\ion{O}{3}] and H$\alpha$ emission within the central kpc (the innermost bin), with intrinsic FWHM values of $538\pm34$ and $509\pm37$~km~s$^{-1}$, respectively, together with \ion{Mg}{2} absorption blueshifted by $389\pm60$~km~s$^{-1}$, establish the presence of a central, metal-bearing outflow. 

\item The coexistence of a steep positive metallicity gradient, vigorous central outflow activity, and ordered large-scale rotational gas motion distinguishes J0217 from typical star-forming galaxies at comparable redshifts. Although we cannot constrain the metallicity of the outflowing gas, we favor preferential removal of enriched material by stellar feedback from the galaxy center, potentially followed by reaccretion of metals at larger radii, as the origin of its inverted abundance profile.

\end{enumerate}

Hence, J0217 offers an important case of a phase of early galaxy evolution in which intense stellar feedback redistributes metals without disrupting ordered large-scale gas motions. The coexistence of these properties provides a guiding test of stellar feedback and metal transport for cosmological simulations. Future spatially resolved measurements of outflow metallicities and deeper auroral-line observations for more UV-luminous galaxies at similar redshift will help to establish the physical origin and observable lifetime of such inverted metallicity profiles. With the powerful capabilities of JWST to resolve the chemical and dynamical structure of distant galaxies, systems such as J0217 offer a new window into how the earliest galaxies produced and redistributed their metals alongside their mass assembly and disk formation.

\section*{Acknowledgments}
\begin{acknowledgments}

Based on observations with the NASA/ESA/CSA James Webb Space Telescope obtained from the Data Archive at the Space Telescope Science Institute, which is operated by the Association of Universities for Research in Astronomy, Incorporated, under NASA contract NAS5-
03127. Support for Program number JWST-GO-01657 was 
provided through a grant from the STScI under NASA contract NAS5-03127. MG and RLS acknowledge support from grant JWST-GO-01657.011-A.

YH was supported by JSPS KAKENHI Grant Numbers JP22K21349, JP24KK0065, JP24H00245, and 26K00731, the JSPS Core-to-Core Program (JPJSCCA20210003), the Sumitomo Foundation, the Ito Science Promotion Society, and the Yamaguchi Scholarship Foundation.

We also thank Ali Ahmad Khostovan for helpful discussions and
assistance during the early stages of the emission-line
fitting analysis. We also thank Paul Torrey and Alex M. Garcia for valuable discussions on the physical interpretation of our results.

\end{acknowledgments}
\facilities{JWST(NIRSpec), JWST(NIRCam)}

\clearpage
\restartappendixnumbering
\appendix

\renewcommand{\theHfigure}{appendix.\Alph{section}.\arabic{figure}}
\renewcommand{\theHtable}{appendix.\Alph{section}.\arabic{table}}

\raggedbottom

\section{Kinematic Decomposition of \texorpdfstring{H$\beta$}{H\unichar{946}}}
\label{app:hbeta_joint}
To investigate whether the broad emission detected in [\ion{O}{3}] and H$\alpha$ is also present in H$\beta$, we first fitted the H$\beta$ profile independently in the stacked spectrum of the innermost radial bin. The broad component did not satisfy the detection criteria adopted 
in Section~\ref{sec:outflow_kinematics}. Given the lower S/N of H$\beta$, we simultaneously fitted H$\beta$ and 
the stronger [\ion{O}{3}]~$\lambda\lambda4960,5008$ doublet to better constrain the kinematics of the broad component, requiring the corresponding narrow and broad components of H$\beta$ and [\ion{O}{3}] to share common redshifts and intrinsic velocity dispersions, while allowing their fluxes to vary independently. We accounted for instrumental broadening at the wavelength 
of each transition and estimated parameter uncertainties from 1000 Monte Carlo perturbations and simultaneous refitting of the two spectral regions. 

\begin{figure}[H]
    \centering
    \includegraphics[width=\textwidth]
    {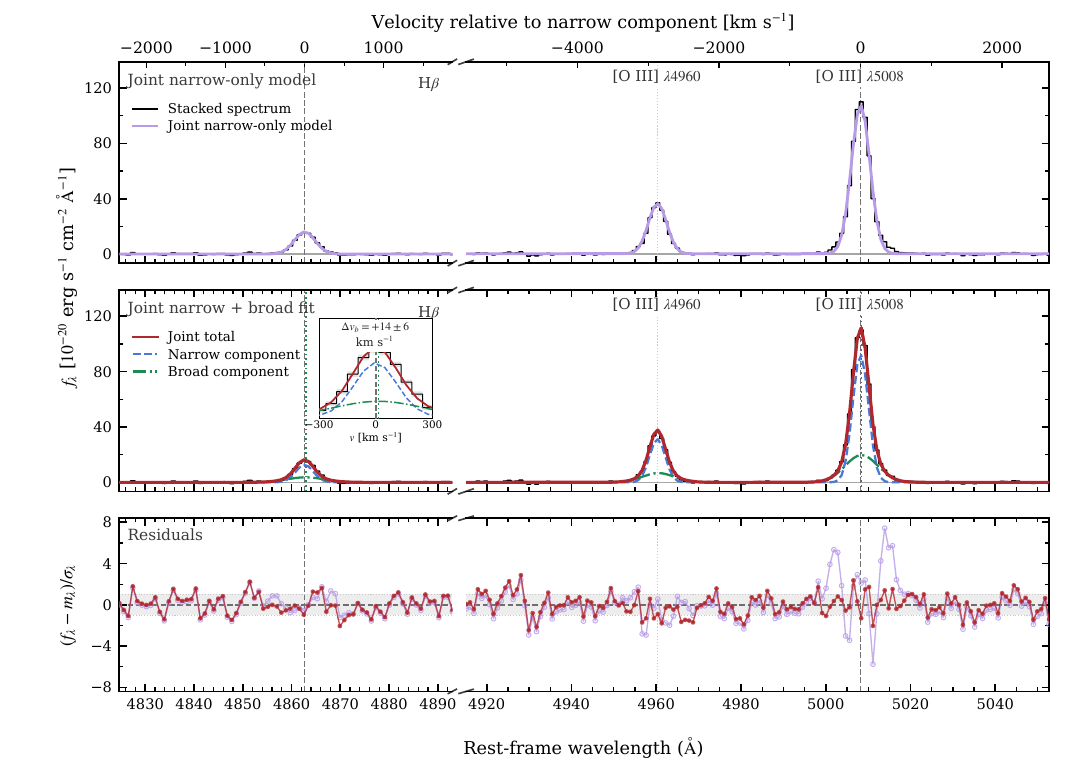}
    \caption{Simultaneous fitting of H$\beta$ and 
    [\ion{O}{3}]~$\lambda\lambda4960,5008$ in the innermost radial bin ($r<0.1653^{\prime\prime}$) 
    of J0217-0208. The top panel shows the observed spectra (black) and the joint narrow-only model (purple). The middle panel shows the joint narrow+broad fit, including the total model (red), narrow components (blue dashed), and broad 
    components (green dash-dotted). Gray shading indicates the $1\sigma$ spectral uncertainties. The bottom panel compares the normalized residuals of the two models. The inset shows the H$\beta$ 
    profile within $\pm300$~km~s$^{-1}$ of the narrow centroid, together with the broad-component velocity offset shared by H$\beta$ and [\ion{O}{3}].}
    \label{fig:appendix_hbeta_joint}
\end{figure}

Figure~\ref{fig:appendix_hbeta_joint} shows the simultaneous narrow-only and narrow+broad fits, together with their residuals. The derived H$\beta$ parameters are summarized 
in Table~\ref{tab:appendix_hbeta_joint}.
The joint fit yields a broad H$\beta$ component with $\mathrm{S/N}=5.52$ and a broad flux fraction of $0.373\pm0.062$. Under the assumption of shared kinematics, including broad H$\beta$ emission is 
favored by $\Delta\mathrm{BIC}=31.0$ relative to a model without the broad component.  

This also allows us to clearly address a consistency that the [\ion{O}{3}] kinematics obtained from the simultaneous 
fit are consistent with those derived independently 
(Table~\ref{tab:ha_oiii_broad}). However, a model allowing 
an independently fitted single Gaussian for H$\beta$ 
remains statistically competitive, according to a detection criteria we adopted in the analysis. We therefore interpret 
the joint fit as supporting evidence for broad H$\beta$ 
emission rather than an independent detection. 

\begin{table}[H]
    \centering
    \caption{Parameters of the H$\beta$ decomposition obtained from the simultaneous fitting of H$\beta$ 
    and [\ion{O}{3}] in the innermost radial bin. The intrinsic velocity dispersions, FWHM, and broad-component centroid offset are in km~s$^{-1}$. $\Delta\mathrm{BIC}$ quantifies the statistical preference for including broad H$\beta$ emission under the assumption of shared kinematics.}
    \label{tab:appendix_hbeta_joint}

    \begingroup
    \small
    \renewcommand{\arraystretch}{0.92}
    \setlength{\tabcolsep}{3pt}

    \begin{tabular*}{\columnwidth}
    {@{\extracolsep{\fill}}lc@{}}
        \hline
        Profile features & H$\beta$ \\
        \hline

        Radial range
        & $r<0.1653^{\prime\prime}$ \\

        Broad-component S/N
        & 5.52 \\

        Conditional $\Delta{\rm BIC}$
        & 31.0 \\

        Broad flux fraction
        & $0.373\pm0.062$ \\

        Intrinsic narrow dispersion
        & $98.4\pm2.5$ \\

        Intrinsic broad dispersion
        & $225.0\pm14.1$ \\

        Intrinsic broad FWHM
        & $530\pm33$ \\

        Broad centroid offset
        & $+14\pm6$ \\

        \hline
    \end{tabular*}
    \endgroup
\end{table}

\Needspace{6\baselineskip}
\section{Metallicity Gradients from Alternative Calibrations}
\label{app:alternative_calibrations}
To examine the dependence of the inferred metallicity gradient on the adopted strong-line calibration, we derived oxygen abundances from the same five stacked radial-bin spectra using the calibrations of \citet{Cataldi2025}, \citet{Bian2018}, \citet{Curti2020}, and \citet{Nakajima2022}. We followed the fitting procedure described in Section~\ref{sec:strongline_metallicity},
using the available diagnostics and their corresponding line-ratio definitions for each calibration. 

\begin{figure}[!htbp]
    \centering
    \includegraphics[width=3.50in]
    {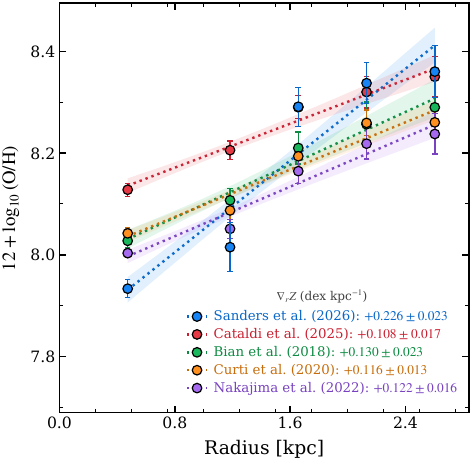}
    \caption{Radial gas-phase oxygen abundance profiles of J0217-0208 derived from the five stacked radial-bin spectra using different strong-line metallicity calibrations. The fitted metallicity gradients and their corresponding $1\sigma$ uncertainties are indicated for each calibration.}
    \label{fig:alternative_calibrations}
\end{figure}

Figure~\ref{fig:alternative_calibrations} compares the resulting radial metallicity profiles with that obtained using our adopted calibrations of \citet{Sanders2026}.
All the other four calibrations give positive  metallicity gradients, although their slopes are on average $\simeq 0.11$ dex kpc$^{-1}$ shallower than our adopted value of
$+0.226\pm0.023$ dex kpc$^{-1}$. The magnitude of the inferred gradient is therefore sensitive to the adopted calibration, but its positive sign is consistently recovered across all the calibrations tested.

\Needspace{6\baselineskip}
\section{Additional Nebular Line-Ratio Diagnostics}
\label{app:additional_ratios}

\begin{figure}[H]
    \centering
    \includegraphics[width=\textwidth]
    {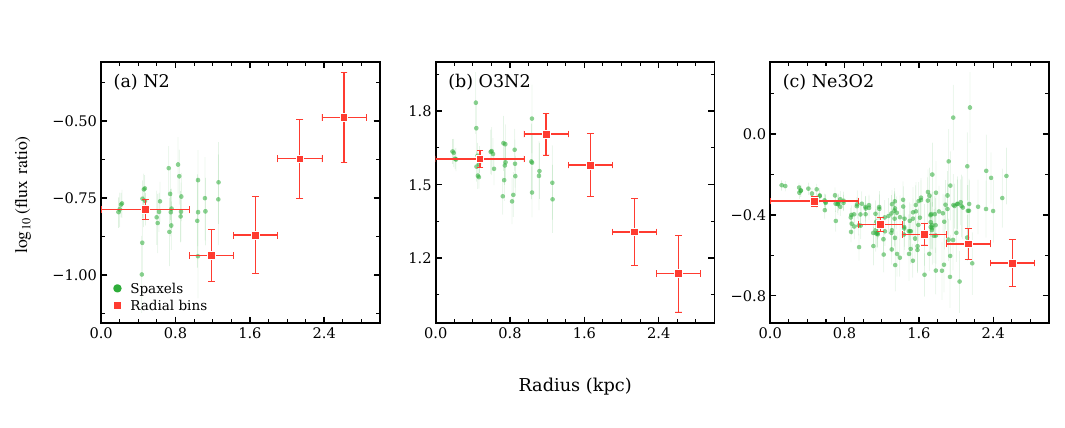}
    \caption{Radial profiles of three additional dust-corrected
    emission-line ratios in J0217-0208:
    (a) N2 = $\log_{10}($[\ion{N}{2}]~$\lambda6585$/H$\alpha)$,
    (b) O3N2 = $\log_{10}\{($[\ion{O}{3}]~$\lambda5008$/H$\beta)/
    ($[\ion{N}{2}]~$\lambda6585$/H$\alpha)\}$, and
    (c) Ne3O2 = $\log_{10}($[\ion{Ne}{3}]~$\lambda3869$/
    [\ion{O}{2}]$_{\rm tot})$,
    where [\ion{O}{2}]$_{\rm tot}$ denotes the summed $\lambda\lambda3727,3730$ doublet flux. Green circles show individual spaxel measurements, while red squares show measurements from stacked radial-bin spectra. Vertical error bars indicate the $1\sigma$ uncertainties, and horizontal error bars indicate the radial extent
    of each annulus. These ratios are not included in the adopted strong-line metallicity fit.
    }
    \label{fig:additional_ratios}
\end{figure}

Figure~\ref{fig:additional_ratios} presents the radial profiles of three additional dust-corrected strong-line ratios (N2, O3N2, and Ne3O2). The stacked radial-bin measurements show an overall increase in N2 and a decrease in O3N2 and Ne3O2 toward larger radii. These ratios are not included in the adopted strong-line metallicity analysis but provide complementary constraints on the radial variations in metallicity and ionization conditions, as discussed in Section~\ref{sec:metallicity_systematics}.

\Needspace{6\baselineskip}
\section{Matched-Spaxel Comparison of Strong-Line and
Direct-Method Abundances}
\label{app:metallicity_comparison}

\begin{figure}[H]
    \centering
    \includegraphics[width=3.50in]
    {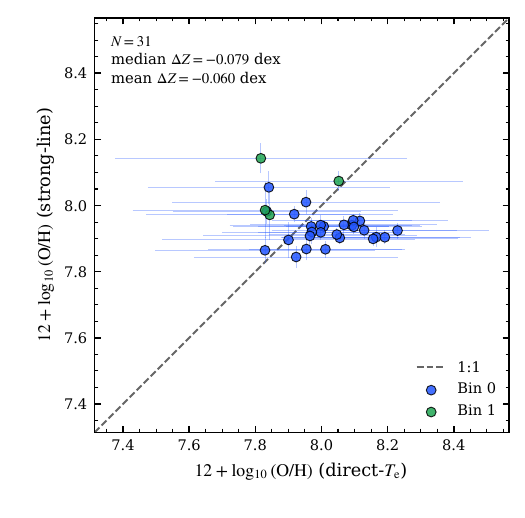}
    \caption{Comparison of the strong-line and direct electron-temperature oxygen metallicities for spatially matched individual spaxels in J0217-0208. The horizontal and vertical error bars represent
    the $1\sigma$ uncertainties.}
    \label{fig:appendix_metallicity_comparison}
\end{figure}

Figure~\ref{fig:appendix_metallicity_comparison} compares the strong-line and direct-$T_{\rm e}$ metallicities 
for the common spaxels with values from both the methods. The spaxels are color-coded according to their radial-bin 
assignments defined in Section~\ref{sec:spatial_geometry}. 
The median and mean offsets are $-0.079$ and $-0.060$~dex, respectively, indicating a small systematic difference 
between the two methods, as discussed in 
Section~\ref{sec:metallicity_systematics}.

\Needspace{6\baselineskip}
\section{Auroral-Line Spectra in the Inner Radial Bins}
\label{app:auroral_spectra}

\begin{figure}[H]
    \centering
    \includegraphics[width=3.50in]
    {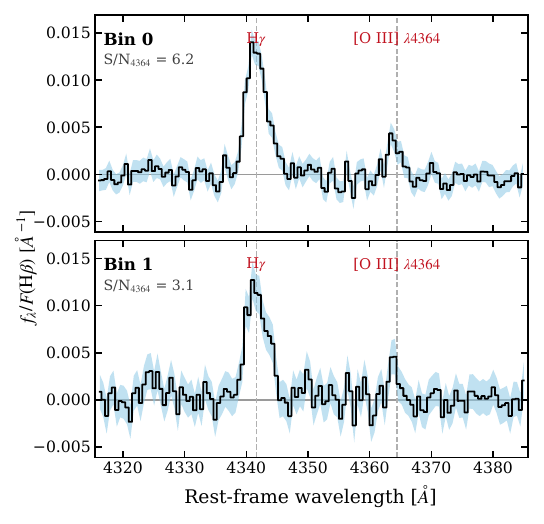}
    \caption{Stacked rest-frame optical spectra of J0217-0208 covering H$\gamma$ and [\ion{O}{3}]~$\lambda4364$ in the two innermost radial bins. The black stepped curves show the G235H spectra, and the light-blue shading indicates the corresponding $1\sigma$ uncertainties. The detection significance of [\ion{O}{3}]~$\lambda4364$ is indicated in each panel. The flux density and uncertainties are normalized by the integrated H$\beta$ flux, as in 
Figure~\ref{fig:radial_bin_spectra}.}
    \label{fig:appendix_auroral_spectra}
\end{figure}

Figure~\ref{fig:appendix_auroral_spectra} shows the spectral region containing H$\gamma$ and [\ion{O}{3}]~$\lambda4364$ 
in the two innermost stacked radial-bin spectra. The auroral line is detected with $\mathrm{S/N}=6.2$ and $3.1$ in bins 0 and 1, respectively. These detections enable the direct-$T_{\rm e}$ metallicity values and auroral-line excitation diagnostics presented in Sections~\ref{sec:direct_metallicity_results} 
and~\ref{ionization_results}.

\clearpage

\bibliographystyle{aasjournal}
\bibliography{references}

\end{document}